\documentclass{aa}  

\usepackage{graphicx}
\usepackage{txfonts}
\usepackage{booktabs}
\usepackage{pdflscape}
\usepackage{longtable}  
\usepackage{placeins}
\usepackage{float}
\usepackage[colorlinks=false, linkcolor=blue]{hyperref}
\usepackage{afterpage} 
\usepackage{orcidlink}
\usepackage{lipsum}
\usepackage{orcidlink}
\defcitealias{GaiaDR4}{Gaia Collaboration 2026}

\begin{document}

\title{The internal rotation of the Milky Way dwarf satellites revealed by \textit{Gaia} Data Release 4}
\titlerunning{Internal rotation with \textit{Gaia} DR4}
\authorrunning{A. M. Martínez-García}
\author{Alberto Manuel Martínez-García\inst{\ref{IAA}}\orcidlink{0000-0001-9755-3872}
        \and Andrés del Pino\inst{\ref{IAA}}\orcidlink{0000-0003-4922-5131}
		\and Roeland P. van der Marel\inst{\ref{STScI},\ref{JHU}}\orcidlink{0000-0001-7827-7825}
		\and Giuseppina Battaglia\inst{\ref{IAC}, \ref{ULL}}\orcidlink{0000-0002-6551-4294}
		\and Ewa L. Łokas\inst{\ref{CAMK}}\orcidlink{0000-0001-7138-8899}
        \and Laura L. Watkins\inst{\ref{AURA}}\orcidlink{0000-0002-1343-134X}
        \and Jose María Arroyo-Polonio\inst{\ref{IAC}}
        \and Salvador Cardona-Barrero\inst{\ref{ULL},\ref{IAC}}\orcidlink{0000-0002-9990-4055}
		\and Kevin A. McKinnon\inst{\ref{UT}}\orcidlink{0000-0001-7494-5910}
        \and Guillaume F. Thomas\inst{\ref{ULL},\ref{IAC}}\orcidlink{0000-0002-2468-5521}
        \and Jairo A. Alzate-Trujillo\inst{\ref{IAA}}\orcidlink{0000-0002-8351-8854}
        }

\institute{Instituto de Astrofísica de Andalucía, CSIC, Glorieta de la Astronomía, 18008 Granada, Spain\label{IAA} \email{ammartinez@iaa.csic.es}
          \and Space Telescope Science Institute, 3700 San Martin Drive, Baltimore, MD 21218, USA\label{STScI}
          \and Center for Astrophysical Sciences, The William H. Miller III Department of Physics \& Astronomy, Johns Hopkins University, Baltimore, MD 21218, USA\label{JHU}
          \and Instituto de Astrof\'isica de Canarias, calle Vía L\'actea s/n, E-38205 La Laguna, Tenerife, Spain\label{IAC}
          \and Departamento de Astrof\'isica, Universidad de La Laguna, Avenida Astrof\'isico Francisco S\'anchez s/n, E-38206 La Laguna, Spain\label{ULL}
          \and Nicolaus Copernicus Astronomical Center, Polish Academy of Sciences, Bartycka 18, 00-716 Warsaw, Poland\label{CAMK}
          \and AURA for the European Space Agency (ESA), Space Telescope Science Institute, 3700 San Martin Drive, Baltimore, MD 21218, USA\label{AURA}
          \and David A. Dunlap Department of Astronomy \& Astrophysics, University of Toronto, 50 St George Street, Toronto, ON M5S 3H4, Canada\label{UT}
          }
\date{Received XXXXXX; accepted XXXXX}
 
\abstract{We present an analysis of the internal kinematics of dwarf galaxies in the vicinity of the Milky Way (MW), using proper motions (PMs) from \textit{Gaia} Data Release 4 (DR4). We selected member stars with \texttt{GetGaia}~2.0 and projected their PMs into radial, $V_R$ (expansion/contraction), and tangential, $V_T$ (rotation), velocity components in the plane of the sky with respect to the centre of each galaxy. We derived the mean internal kinematics of 14 dwarfs: seven classical dwarf spheroidal galaxies (dSphs), six ultra-faint dwarfs, and the dwarf irregular NGC~6822. None of the galaxies shows evidence of expansion or contraction. We detect rotation in the plane of the sky in Fornax at the $\sim$3--4$\sigma$ level ($|V_T| = 1.7^{+0.5}_{-0.4}$\,km\,s$^{-1}$) and find significant rotation signals in Sextans and NGC~6822, while Coma Berenices, Reticulum~II, and Sculptor show signals of lower significance. We also derived rotation profiles for the galaxies with the largest samples of member stars. That of Sculptor hints at counter-rotation between its inner and outer regions, whereas that of Fornax resembles a genuine rotation curve, peaking at $\sim$4\,km\,s$^{-1}$ at 0.75 half-light radii and flattening at $\sim$2.5\,km\,s$^{-1}$ beyond. This is the first rotation curve in the plane of the sky resolved for a classical dSph other than Sagittarius. Combining our plane-of-sky rotation with published line-of-sight velocity gradients, we find that the total rotation of the classical dSphs studied here is not enough to account for their flattening. This suggests that, although some of them show evidence of rotation, they are pressure-supported systems, flattened by anisotropic velocity dispersions.}

\keywords{galaxies: dwarf --
          galaxies: kinematics and dynamics --
          Local Group
          }

\maketitle
\nolinenumbers

\section{Introduction}

The satellites of the Milky Way (MW) are an ideal laboratory for studying dwarf galaxies thanks to their number and proximity: about 60 dwarf satellites are currently confirmed (\citealt{Doliva-Dolinsky2025}), and they are close enough for their stellar populations to be resolved. Most of them are either dwarf spheroidal galaxies (dSphs) --- gas-poor, pressure-supported systems with no ongoing star formation (\citealt{Weisz2014, Wheeler2017, Putman2021, Savino2025}) --- or their fainter and more numerous counterparts, the ultra-faint dwarfs (UFDs; see \citealt{Simon2019}). As the most dark-matter-dominated systems known, they are key test-benches for the nature of dark matter (DM) and for testing cosmological models on small scales (\citealt{Bullock2017}). Their internal kinematics are central to this: they constrain their mass, the velocity anisotropy, and the DM density profile (cusp vs. core), while ordered motions such as rotation also trace the processes and interactions that shaped these systems (\citealt{Battaglia2022b}).

Rotation is particularly informative about the origin and evolution of dwarfs. In the Local Group (LG), dSphs and UFDs are mostly found close to the MW and M31, whereas gas-rich dwarf irregulars (dIrrs), which often show internal rotation, lie in the outskirts or in isolation. This morphology--density relation (\citealt{Einasto1974}) has long been interpreted as evidence that dSphs may descend from dIrr-like progenitors transformed by their hosts through tidal stirring, ram-pressure stripping, and other environmental mechanisms (\citealt{Mayer2010} and references therein). In this scenario, rotation is progressively erased at each pericentre, but a residual signal can survive to the present day (\citealt{Klimentowski2009, Kazantzidis2011, Lokas2015}). 
Similarly, nearly half of the dSph satellites of MW/M31 analogues of the IllustrisTNG50 cosmological hydrodynamical simulation (\citealt{Marinacci2018, Naiman2018, Nelson2018, Nelson2019b, Pillepich2018a, Pillepich2019, Springel2018}), retain non-negligible rotation today (\citealt{MartinezGarcia2023b}).

Detecting such rotation in the dSphs and UFDs of the LG has, however, proven difficult. Lacking gas, these systems can only be studied through their individual stars, whose motions must be measured with very high precision. Historically, studies have relied on line-of-sight velocities ($v_{\rm los}$) of samples of tens to a few thousand stars, mostly to search for velocity gradients. Most found no strong evidence of coherent motions (e.g. \citealt{Wilkinson2004, Munoz2006, Koch2007a, Wheeler2017}), although gradients have been reported in Carina, Draco, Fornax, Sculptor, Sextans, and Ursa Minor (\citealt{Kleyna2002, Battaglia2008a, Battaglia2011, Amorisco2012, Zhu2016, delPino2017, Pace2020}), some of them interpreted as rotation. The origin of such gradients is, however, difficult to ascertain. Besides intrinsic rotation, they can be induced by tidal interactions or disruption, or by the projection of the systemic transverse motion onto the line of sight, the so-called ``perspective rotation'' (\citealt{Feast1961}), which could not always be properly corrected without precise systemic proper motions (PMs).

The \textit{Gaia} mission (\citealt{GaiaCollaboration2016}) has radically transformed the study of the stellar kinematics of the MW satellites. Its second and (early) third data releases (DR2 and EDR3/DR3; \citealt{GaiaDR2, GaiaEDR3}) provided accurate PMs for large numbers of stars in the MW satellites, allowing the derivation of the systemic PMs of most of them (\citealt{Helmi2018, Fritz2018, McConnachie2020a, McConnachie2020b, Li2021, Vitral2021, Battaglia2022, Pace2022, delPino2026}). These enabled the correction of perspective effects in $v_{\rm los}$ gradients (e.g. \citealt{MartinezGarcia2023a, Tolstoy2023, Arroyo-Polonio2024}) and the reconstruction of the satellites' orbits (\citealt{Helmi2018, Simon2018, Patel2020, Li2021, Battaglia2022, Pace2022, MartinezGarcia2026}). Beyond systemic motions, the PMs of individual stars opened the possibility of studying internal kinematics in the plane of the sky. By combining \textit{Hubble Space Telescope} (HST) and \textit{Gaia} astrometry, several studies have measured internal stellar motions and velocity dispersions in Sculptor and Draco (\citealt{Massari2018, Massari2020, Vitral2024, Vitral2025}), while \textit{Gaia} alone revealed, for the first time, rotation in the plane of the sky in the Sagittarius dSph (\citealt{delPino2021}) and in Carina, Fornax, and Sculptor (\citealt{MartinezGarcia2021}).

These detections showed that, although mostly pressure-supported, some dSphs retain a certain degree of ordered motion. Measuring it, however, remains demanding, as  rotation velocities of a few km\,s$^{-1}$ must be recovered from PMs whose uncertainties translate into transverse velocity uncertainties of tens of km\,s$^{-1}$ per star (e.g. $\sim$30\,km\,s$^{-1}$ for the brightest, and thus best-measured, giants in Draco with \textit{Gaia} EDR3; \citealt{Battaglia2022b}). As a result, rotation in the plane of the sky has been measured in only a handful of systems. \textit{Gaia} DR4 \citepalias{GaiaDR4}, with almost twice the time baseline of DR3, improves the precision of the PMs by a factor of about 2.6 and significantly reduces the astrometric systematics (\citealt{Hernandez2026}), making such measurements possible in fainter and more distant dwarfs.

In this work, we extend the analysis of \citet{MartinezGarcia2021} to a larger sample of dwarfs, combining the higher precision of \textit{Gaia} DR4 with an improved stellar membership selection. We measure the internal kinematics in the plane of the sky of 14 dwarf galaxies and, for those with at least a thousand member stars, derive their rotation profiles and study their spatially-resolved kinematics. This paper is organized as follows: Section~\ref{sec:methods} describes the membership selection and the derivation of the internal kinematics, Section~\ref{sec:results} presents our results, and Section~\ref{sec:conclusions} summarizes our conclusions.

\section{Data and methods}
\label{sec:methods}

\subsection{Stellar membership and systemic PMs}
\label{sec:membership}

\begin{figure*}
    \centering
    \includegraphics[scale=0.75]{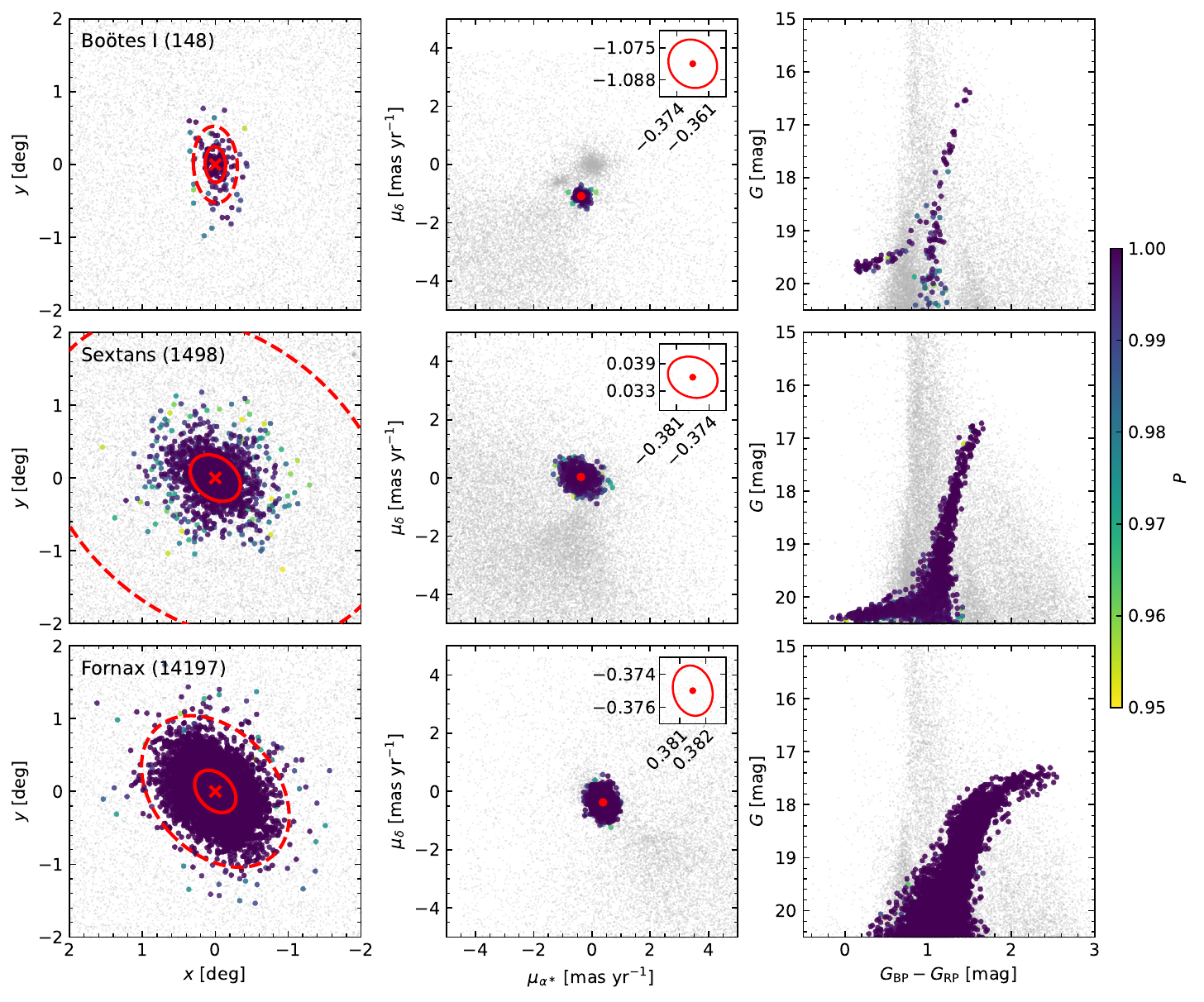}
    \caption{Member stars of Boötes I, Sextans, and Fornax (top to bottom) selected with \texttt{GetGaia} from the \textit{Gaia} DR4 database. Left: spatial distribution in the plane of the sky; red cross marks the centre of the galaxy and the solid and dashed red ellipses mark the half-light radius (\citealt{PaceLVDB}) and the tidal radius (\citealt{Irwin1995, Roderick2016}), respectively. Middle: PM distribution; the red symbol marks the systemic PM  derived by \texttt{GetGaia}. The insets zoom on the ellipse enclosing the $1\sigma$ statistical uncertainty, computed from the covariance matrix. Right: CMD. Members ($P\geq 0.95$) are colour-coded by their membership probability ($P$), and all the stars of the downloaded cone are shown in grey in the background. The number of members of each galaxy is given in parentheses.}
    \label{fig:selectionGetGaia}
\end{figure*}

We select the member stars of dwarf galaxies with \texttt{GetGaia} 2.0\footnote{\url{https://github.com/AndresdPM/GetGaia2}} (\citealt{delPino2026}), applied to \textit{Gaia} DR4.
\texttt{GetGaia} retrieves the \textit{Gaia} sources around the target stellar system and separates its members from the MW foreground by fitting a probabilistic model, whose components describe the system and the field in terms of the positions, astrometry, and photometry of the sources. In each component, the likelihood of a source is the product of its probability densities in PM and parallax (a Gaussian for the system and a mixture of Gaussians for the field, both convolved with the errors of the source), in the colour--magnitude diagram (CMD), and on the sky positions. The output catalogue assigns to every source a membership probability, $P$, equal to its likelihood in the system component divided by the sum of both, and includes its \textit{Gaia} measurements with the calibrations and corrections required by the data release already applied (those of DR4 are described in \citealt{delPino2026b}). \texttt{GetGaia} also provides the systemic PM of the galaxy, given by the mean PM of the object component of the model, together with its covariance matrix.

We apply \texttt{GetGaia} to all the dwarfs listed in the Local Volume Database (LVDB; \citealt{PaceLVDB})\footnote{We use version 1.1.2 of the LVDB, released on 4 November 2026 (commit \texttt{ef9c3b3}).} within 600\,kpc of the MW. This radius encompasses all the MW satellites and some dwarfs beyond its virial radius; at larger distances,  fewer stars are within the reach of \textit{Gaia}, and their transverse velocities are too imprecise to meaningfully derive the internal kinematics of the dwarfs. We exclude from our analysis the Magellanic Clouds and the Sagittarius dSph, whose large angular extent and complex dynamics, shaped by their mutual interaction or with the MW (e.g. \citealt{VasilievBelokurov2020, delPino2021, Lokas2024, BeslaKallivayalil2026}), deserve dedicated studies. For each galaxy, we run \texttt{GetGaia} in its informed (default) mode, providing the position, distance, structural parameters (half-light radius, ellipticity, and position angle) and systemic PM listed in the LVDB (in order to properly credit the works that measured such quantities, the original references can be found in Appendix~\ref{app:LVDBreferences}). When no PM is listed, \texttt{GetGaia} takes as initial guess the most significant overdensity of stars in PM space around the galaxy centre. We configure \texttt{GetGaia}  to only consider stars with $G < 20.5$, to avoid sources with unreliable astrometry (\citetalias{GaiaDR4}; \citealt{Hernandez2026}), and set a member probability threshold of $P \geq 0.95$, in order to select high-confidence members, leaving all other options at their default values.

Figure~\ref{fig:selectionGetGaia} shows the members selected for three of the galaxies analysed in this work (see Section~\ref{sec:kinematics}), Boötes I, Sextans, and Fornax, in the sky, in PM space, and in the colour--magnitude diagram (CMD). We chose them as examples ranging from a sparsely-populated system to the richest one in our sample. In all three cases, the members lie mostly within the tidal radius, their PMs are tightly clustered around the systemic PM, and in the CMD they populate the red giant branch, the asymptotic giant branch, and, in the closest galaxies, the horizontal branch, as expected for galaxies dominated by old and intermediate-age stellar populations. The selection is demonstrated to be trustworthy in all three spaces, with no evidence of significant contamination from the MW field.

\subsection{Internal kinematics derivation}
\label{sec:kinematics}

\begin{table*}
\centering
\caption{Galaxies, member stars, systemic PMs, and global internal kinematics}
\label{tab:summary}
\setlength{\tabcolsep}{2.5pt}
\renewcommand{\arraystretch}{1.4}
\begin{tabular}{lcccccrcrccc}
\toprule
Galaxy & $N_{\rm mem}$ & $N_{\rm eff}$ & $\mu_{\alpha*}$ & $\mu_{\delta}$ & Corr. & \multicolumn{1}{c}{$V_R$} & $|V_R|/\delta V_R$ & \multicolumn{1}{c}{$V_T$} & $|V_T|/\delta V_T$ & $\sigma_v$ & $|V_T|/\sigma_v$ \\
 &  &  & (mas\,yr$^{-1}$) & (mas\,yr$^{-1}$) &  & \multicolumn{1}{c}{(km\,s$^{-1}$)} &  & \multicolumn{1}{c}{(km\,s$^{-1}$)} &  & (km\,s$^{-1}$) &  \\
(1) & (2) & (3) & (4) & (5) & (6) & \multicolumn{1}{c}{(7)} & (8) & \multicolumn{1}{c}{(9)} & (10) & (11) & (12) \\
\midrule
\midrule
Bo\"{o}tes I & 148 & $3.5$ & $-0.368 \pm 0.006$ & $-1.081 \pm 0.006$ & $-0.10$ & $-2.3^{+1.8}_{-1.9}$ & $1.3$ & $+0.6^{+1.5}_{-1.7}$ & $0.4$ & $4.0^{+0.4}_{-0.3}$ & $0.29^{+0.30}_{-0.20}$ \\
Carina & 1670 & $33.3$ & $+0.529 \pm 0.002$ & $+0.122 \pm 0.002$ & $+0.06$ & $-0.6^{+1.0}_{-1.1}$ & $0.6$ & $-0.6^{+1.1}_{-1.1}$ & $0.6$ & $6.6^{+1.2}_{-1.2}$ & $0.13^{+0.15}_{-0.09}$ \\
Carina II & 33 & $5.6$ & $+1.887 \pm 0.007$ & $+0.142 \pm 0.008$ & $-0.34$ & $-1.1^{+1.7}_{-1.8}$ & $0.6$ & $+1.0^{+1.1}_{-1.1}$ & $0.9$ & $3.4^{+1.2}_{-0.8}$ & $0.30^{+0.33}_{-0.21}$ \\
C. Berenices & 32 & $2.8$ & $+0.402 \pm 0.010$ & $-1.693 \pm 0.014$ & $+0.29$ & $-2.3^{+2.0}_{-1.9}$ & $1.1$ & $-3.5^{+2.1}_{-2.0}$ & $1.6$ & $3.3^{+0.6}_{-0.5}$ & $1.03^{+0.64}_{-0.61}$ \\
Draco & 1408 & $101.5$ & $+0.038 \pm 0.002$ & $-0.181 \pm 0.002$ & $+0.03$ & $-0.6^{+0.9}_{-0.9}$ & $0.6$ & $-0.7^{+0.9}_{-0.9}$ & $0.8$ & $9.6^{+0.3}_{-0.2}$ & $0.08^{+0.08}_{-0.06}$ \\
Fornax & 14197 & $823.6$ & $+0.381 \pm 0.001$ & $-0.375 \pm 0.001$ & $-0.13$ & $0.0^{+0.5}_{-0.5}$ & $0.1$ & $-1.7^{+0.4}_{-0.5}$ & $3.9$ & $12.1^{+0.2}_{-0.2}$ & $0.14^{+0.04}_{-0.04}$ \\
Hydrus I & 80 & $11.4$ & $+3.787 \pm 0.007$ & $-1.506 \pm 0.008$ & $-0.03$ & $-0.3^{+0.8}_{-0.8}$ & $0.3$ & $+0.2^{+0.8}_{-0.8}$ & $0.2$ & $2.7^{+0.5}_{-0.4}$ & $0.21^{+0.24}_{-0.15}$ \\
Leo I & 1075 & $2.4$ & $-0.048 \pm 0.005$ & $-0.171 \pm 0.004$ & $-0.08$ & $-3.3^{+6.7}_{-6.7}$ & $0.5$ & $-6.7^{+6.3}_{-6.2}$ & $1.1$ & $9.3^{+0.3}_{-0.3}$ & $0.75^{+0.64}_{-0.51}$ \\
NGC~6822 & 1606 & $7.9$ & $-0.048 \pm 0.003$ & $-0.084 \pm 0.002$ & $+0.22$ & $-6.7^{+8.1}_{-8.3}$ & $0.8$ & $-18.7^{+8.7}_{-8.9}$ & $2.2$ & $23.2^{+1.2}_{-1.2}$ & $0.81^{+0.39}_{-0.37}$ \\
Reticulum II & 43 & $4.7$ & $+2.325 \pm 0.016$ & $-1.368 \pm 0.009$ & $-0.39$ & $-0.2^{+2.0}_{-2.3}$ & $0.1$ & $-2.6^{+1.7}_{-1.5}$ & $1.5$ & $3.6^{+1.0}_{-0.7}$ & $0.70^{+0.50}_{-0.43}$ \\
Sculptor & 5710 & $419.4$ & $+0.107 \pm 0.001$ & $-0.154 \pm 0.001$ & $+0.13$ & $+0.1^{+0.5}_{-0.5}$ & $0.2$ & $-0.6^{+0.5}_{-0.5}$ & $1.3$ & $9.2^{+1.1}_{-1.1}$ & $0.07^{+0.05}_{-0.04}$ \\
Sextans & 1498 & $40.6$ & $-0.378 \pm 0.003$ & $+0.036 \pm 0.003$ & $-0.17$ & $+0.7^{+1.2}_{-1.2}$ & $0.6$ & $-3.3^{+1.3}_{-1.3}$ & $2.6$ & $7.9^{+1.3}_{-1.3}$ & $0.42^{+0.19}_{-0.17}$ \\
Ursa Major II & 42 & $12.1$ & $+1.733 \pm 0.010$ & $-1.909 \pm 0.009$ & $+0.19$ & $+0.6^{+1.6}_{-1.6}$ & $0.4$ & $+0.4^{+1.3}_{-1.3}$ & $0.3$ & $6.3^{+1.1}_{-0.9}$ & $0.14^{+0.16}_{-0.10}$ \\
Ursa Minor & 1714 & $160.6$ & $-0.118 \pm 0.002$ & $+0.054 \pm 0.002$ & $+0.04$ & $+0.8^{+0.7}_{-0.7}$ & $1.2$ & $+0.1^{+0.7}_{-0.7}$ & $0.1$ & $8.9^{+0.3}_{-0.2}$ & $0.05^{+0.06}_{-0.04}$ \\

\bottomrule
\end{tabular}
\tablefoot{Member stars, systemic PMs, and global radial and tangential velocities in the plane of the sky of the galaxies considered in this work ($N_{\rm eff} \geq 2$ and uncertainties in $V_R$ and $V_T$ below their line-of-sight velocity dispersion, see Section~\ref{sec:kinematics}). Columns: (1) galaxy; (2) number of member stars, $N_{\rm mem}$; (3) effective number of stars, $N_{\rm eff}$; (4--5) systemic PM in right ascension ($\mu_{\alpha*}$) and declination ($\mu_{\delta}$), derived with \texttt{GetGaia}; (6) correlation coefficient between $\mu_{\alpha*}$ and $\mu_{\delta}$; (7, 9) global radial and tangential components of the velocity in the plane of the sky, $V_R$ and $V_T$, respectively; (8, 10) significance of $V_R$ and $V_T$, $|V_R|/\delta V_R$ and $|V_T|/\delta V_T$, where $\delta V_j$ ($j=R,T$) is the uncertainty on the side of zero; (11) line-of-sight velocity dispersion, $\sigma_v$, from the LVDB; (12) ratio between $|V_T|$ and $\sigma_v$. The systemic PMs are not corrected for the large-scale systematic offset of the \textit{Gaia} reference frame, and their uncertainties are statistical only, since this offset cancels out in the internal kinematics. The PMs reported in this work are in agreement within $1\sigma$ with the ones reported in \citet{delPino2026b}.}
\end{table*}

To derive the internal kinematics of each dwarf, we refer the motion of each of its member stars to a co-moving reference frame with its origin at the centre of the galaxy following the formalism of \citet{vanderMarel2001} and \citet{vanderMarel2002}, as applied to dSphs by \citet{delPino2021}, \citet{MartinezGarcia2021}, and \citet{MartinezGarcia2023a}. The three-dimensional systemic motion of the galaxy, built from its systemic PM (derived with \texttt{GetGaia}, Section~\ref{sec:membership}), and its systemic line-of-sight velocity (taken from the LVDB),  is subtracted from the sky-projected velocity field. The relative velocity of each individual star, with respect to the dwarf centre, is then decomposed into three orthogonal components:
\begin{equation}
v_{S,i} \equiv \frac{{\rm d}D_i}{{\rm d}t}, \qquad
v_{R,i} \equiv D_i\,\frac{{\rm d}\rho_i}{{\rm d}t}, \qquad
v_{T,i} \equiv D_i \sin\rho_i\,\frac{{\rm d}\phi_i}{{\rm d}t},
\label{eq:components}
\end{equation}
where $D_i$ is the heliocentric distance of the $i$-th star, $\rho_i$ its angular distance to the centre, and $\phi_i$ its position angle, measured from North towards East. $v_{S,i}$ is thus the line-of-sight component, and $v_{R,i}$ and $v_{T,i}$ are the radial (expansion or contraction) and tangential (rotation) components in the plane of the sky; $v_{T,i} > 0$ corresponds to anticlockwise rotation as seen on the sky, and $v_{R,i} > 0$ to expansion. The individual velocities are also decomposed in Cartesian components, $(v_{x,i}, v_{y,i}, v_{z,i})$, with the $x$-axis antiparallel to the RA axis, the $y$-axis parallel to the Dec axis, and the $z$-axis pointing towards the observer from the centre of the dwarf (see Figure 2 of \citealt{MartinezGarcia2023a}). The derivation of all these velocity components in terms of observables can be found in Section~6 of \citet{delPino2021} (note, however, that in this paper the velocity components are renamed, so $v_S$, $v_R$, and $v_T$ correspond to $v_1$, $v_2$ and $v_3$ in \citealt{delPino2021}, respectively). 
We assume that all the stars of the galaxy are located at the same distance, $D_0$, and that their line-of-sight velocity is the systemic of the dwarf, an approximation whose effect on the velocity components is negligible.

We derive the uncertainties of the velocity components of each star ($\delta v_{j,i}$, where $j = x, y, z, S, R, T$) with a Monte Carlo (MC) scheme that propagates  the known sources of error through the transformation described above. In each of $N_{\rm MC} = 10^4$ realisations, the position and PM of every individual star are drawn from a multivariate normal distribution centred on their measured values, with the covariance given by the \textit{Gaia} uncertainties (including the corrections applied by \texttt{GetGaia}, Section~\ref{sec:membership}) and correlation coefficients. The quantities that define the reference frame, which are common to all the stars of a galaxy, are drawn once per realisation: the systemic PM, from the statistical covariance provided by \texttt{GetGaia}, and the distance and systemic line-of-sight velocity, from normal distributions based on the nominal values and uncertainties listed in the LVDB. 
The uncertainty of each velocity component of each star is then the standard deviation of its values over the $N_{\rm MC}$ realisations.

Finally, we measure the global radial and tangential velocities in the plane of the sky of each galaxy, $V_R$ and $V_T$, respectively. We do not measure the line-of-sight component, $V_S$: since all the stars are assigned the systemic line-of-sight velocity, $v_{S,i}$ carries no information on the internal kinematics. $V_R$ and $V_T$ are derived with a bootstrap of $N_{\rm boot} = 10^4$ iterations. In each iteration, we draw $N_{\rm mem}$ stars at random with replacement from the $N_{\rm mem}$ members of the galaxy. We then compute the velocity components of the selected stars, keeping their measured positions and PMs, which are not perturbed. For this, the systemic PM, distance, and systemic line-of-sight velocity of the galaxy, which define the reference frame, are drawn from their uncertainties as in the MC described above, once per iteration, so that all the stars of the iteration share the same reference frame. Finally, we compute the weighted mean of the resulting $v_{R,i}$ and $v_{T,i}$, with weights $w_{j,i} = 1/(\sigma_v^2 + \delta v_{j,i}^2)$. Here, $\delta v_{j,i}$ is the uncertainty of the velocity component $j = R, T$ of star $i$, obtained with the MC and used only to weight the stars, and $\sigma_v$ is the line-of-sight velocity dispersion of the galaxy (taken from the LVDB), which we use as a proxy for the dispersion in the plane of the sky, since both are usually comparable in the dSphs where they have been measured \citep{Massari2018, Massari2020, delPino2026b}. The final $V_R$ and $V_T$ are the medians of their distributions over the iterations, with uncertainties, $\delta V_R$ and $\delta V_T$, given by their 16th and 84th percentiles.
Net positive (negative) values of $V_R$ indicate expansion (contraction), and non-zero values of $V_T$ indicate rotation in the plane of the sky, with positive values corresponding to anticlockwise rotation.

In our analysis, we consider only the dwarfs whose member stars carry enough information to constrain their internal kinematics,  which we quantify with the effective number of stars, defined as follows: 

\begin{equation}
N_{\rm eff} = \sum_i P_i \, \frac{\sigma_v^2}{\sigma_v^2 + \delta v_{T,i}^2},
\label{eq:neff}
\end{equation}
where $P_i$ is the membership probability of each star. The effective number of stars can also be measured with $ \delta v_{R,i}$, which yields very similar results.
For a galaxy to be considered for our analysis, we require it to have $N_{\rm eff} \geq 2$. Since the rotation, expansion, or contraction of a galaxy can only be constrained if $\delta V_R$ and $\delta V_T$ are smaller than its velocity dispersion, we also require $\delta V_R, \delta V_T < \sigma_v + \delta\sigma_v$, where $\delta\sigma_v$ is the uncertainty of $\sigma_v$. The galaxies that fulfil both criteria constitute our final sample, listed in Table~\ref{tab:summary} together with their number of member stars, effective number of stars, systemic PMs, and global velocities.

We note that the astrometry of \textit{Gaia} DR4 is affected by systematics, having a large- and a small-scale component (\citealt{Hernandez2026}). The large-scale one, an offset of the reference frame that varies on angular scales larger than the galaxies, shifts the PMs of all stars of the dwarf and its systemic PM  nearly equally, and thus cancels out in the relative velocities. The small-scale component, however, varies on scales comparable to the size of the galaxies, and thus it may not cancel out. Nevertheless, \citet[see their Appendix~C]{delPino2026b} found no evidence of spatially-correlated errors in the DR4 PMs of the member stars of the classical dSphs, and constrained their amplitude to less than 4.8\,$\mu$as\,yr$^{-1}$ at the 95\% confidence level, more than four times lower than in EDR3. In Fornax, where these errors are best constrained, their amplitude is compatible with zero ($a^2 = 5 \pm 7\,\mu$as$^2$\,yr$^{-2}$, for a covariance $a^2/(1 + \theta/0\fdg3)$, \citealt{delPino2026b}) . We did not correct for them, but we propagated this covariance through our weighted mean. Errors with the amplitude measured in Fornax would increase the uncertainty of its $V_T$ from 0.45 to 0.58\,km\,s$^{-1}$, and errors at the upper limit to 0.91\,km\,s$^{-1}$. Relative to their statistical uncertainties, the increase is smaller in the other galaxies. Unless stated otherwise, the uncertainties quoted in this paper are statistical only (see also Sections~\ref{sec:global} and \ref{sec:profiles}, where we simulate these systematics).

To validate our method and uncertainties, we repeated our analysis on mock galaxies without rotation, expansion, or contraction (Appendix~\ref{app:mocks}). These tests show that our method introduces no spurious signals and that our uncertainties are realistic for all galaxies, including those with the fewest members.

\section{Results and discussion}
\label{sec:results}

\subsection{Global internal kinematics}
\label{sec:global}
\begin{figure}
    \centering
    \includegraphics[width=\linewidth]{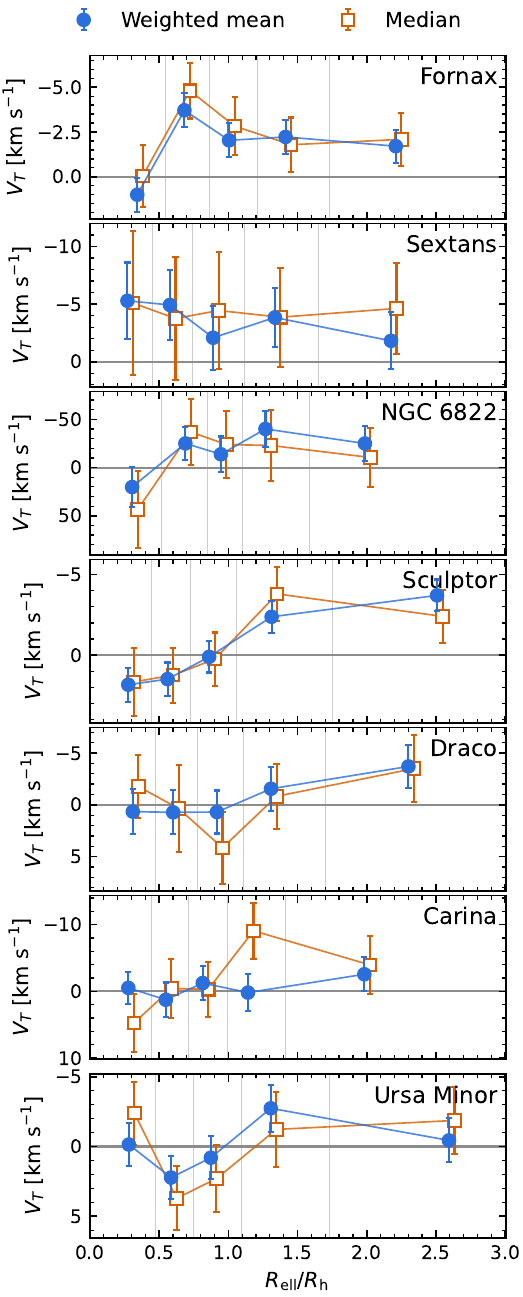}
    \caption{Tangential velocity in the plane of the sky, $V_T$, in bins of elliptical radius normalised by the half-light radius. Blue filled circles and orange open squares show the weighted mean and the median of each bin, placed at its median radius and slightly shifted for clarity. Grey vertical lines mark the bin edges. The panels are ordered from top to bottom by decreasing significance of their global $V_T$. Note that $V_T$ is plotted with an inverted y axis.}
    \label{fig:profiles}
\end{figure}

\begin{figure*}
    \centering
    \includegraphics[width=\linewidth]{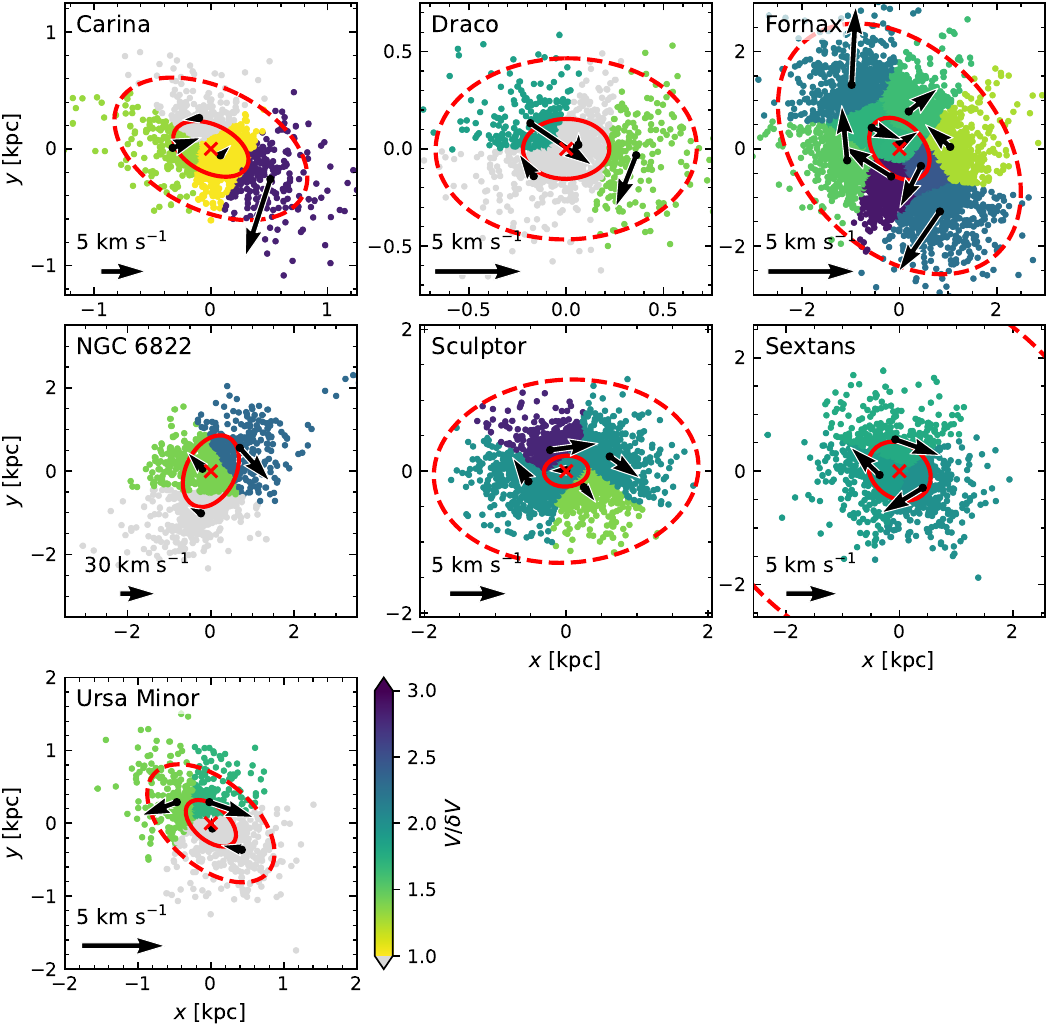}
    \caption{Spatially resolved internal kinematics in the plane of the sky. The member stars of each galaxy are divided into Voronoi cells containing similar numbers of stars, adapted to the size of each sample. Black arrows show the weighted-mean internal velocity of each cell, with a reference arrow in the bottom-left corner of each panel. Stars are coloured by the significance of the velocity of their cell, $V/\delta V$, that is, the modulus of the velocity divided by its uncertainty, on the same scale for all the galaxies. Cells with $V/\delta V < 1$ are shown in grey. The red cross marks the centre of the galaxy, and the solid and dashed red ellipses its half-light and tidal radii, respectively.}
    \label{fig:maps}
\end{figure*}

We derived the global radial ($V_R$) and tangential ($V_T$) components of the velocity in the plane of the sky for 14 LG dwarf galaxies (see Table~\ref{tab:summary}).  The sample of galaxies spans a variety of systems: one dIrr, 7 classical dSphs, and 6 UFDs, of which three are potential satellites of the Large Magellanic Cloud (LMC): Carina~II, Hydrus~I, and Reticulum~II \citep{Patel2020, Battaglia2022, CorreaMagnus2022, Vasiliev2024, MartinezGarcia2026}. For several of these galaxies, from ultra-faint systems such as Coma Berenices and Reticulum~II to NGC~6822, half a megaparsec away, these are the first measurements of the internal motions in the plane of the sky, a regime beyond the reach of all previous \textit{Gaia} releases.

We find no evidence of significant expansion or contraction in the plane of the sky in the galaxies of our sample: the values of $V_R$ of most galaxies are compatible with zero, the largest deviations being those of Bo\"otes~I ($V_R = -2.3^{+1.8}_{-1.9}$\,km\,s$^{-1}$, $\sim$1.3$\sigma$), Ursa Minor ($+0.8^{+0.7}_{-0.7}$\,km\,s$^{-1}$, $\sim$1.2$\sigma$), and Coma Berenices ($-2.3^{+2.0}_{-1.9}$\,km\,s$^{-1}$, $\sim$1.1$\sigma$). The analysis with mock galaxies (Appendix~\ref{app:mocks}) provides an independent measure of the significance of each velocity measurement, which does not rely on our uncertainties: the fraction $p$ of mocks without rotation, expansion, or contraction that yield a velocity at least as large, in absolute value, as the measured one. A small $p$ indicates that the measured velocity is unlikely to arise from noise alone. For $V_R$, $p \geq 0.22$ in all galaxies, confirming that none of the measured deviations is significant (Figure~\ref{fig:mocksVR}).

In turn, the values of $V_T$ reveal evidence of rotation in the plane of the sky in some of the studied galaxies. The clearest case is Fornax, whose rotation is detected at $\sim$4$\sigma$ ($V_T = -1.7^{+0.4}_{-0.5}$\,km\,s$^{-1}$, $p < 0.001$; $\sim$3$\sigma$ when including the small-scale systematics measured by \citealt{delPino2026b}, Section~\ref{sec:kinematics}). Sextans and NGC~6822 also show significant rotation signals ($V_T = -3.3^{+1.3}_{-1.3}$\,km\,s$^{-1}$, $\sim$2.6$\sigma$, $p = 0.01$, and $V_T = -18.7^{+8.7}_{-8.9}$\,km\,s$^{-1}$, $\sim$2.2$\sigma$, $p = 0.03$, respectively). Coma Berenices, Reticulum~II, and Sculptor have non-zero values of $V_T$ at the $\sim$1.3--1.6$\sigma$ level, but with $p = 0.11$, 0.15, and 0.17, respectively, so their significance is low. Leo~I also has a non-zero value of $V_T$ ($-6.7^{+6.3}_{-6.2}$\,km\,s$^{-1}$, $\sim$1.1$\sigma$), but with $p = 0.26$ it is not significant, and the values of the remaining galaxies are compatible with no rotation. The largest rotation signal corresponds to NGC~6822, a gas-rich dIrr located beyond the virial radius of the MW, whose rotation is well established from both its \ion{H}{i} content (e.g. \citealt{Weldrake2003, Namumba2017}) and the line-of-sight velocities of its stars \citep{Thompson2016, Belland2020}. The rotation signals of the dSphs of our sample are generally low, with a median $|V_T|$ of $\sim$0.7\,km\,s$^{-1}$, comparable to that predicted for MW dSph analogues in TNG50 (1.08\,km\,s$^{-1}$; \citealt{MartinezGarcia2023b}). We note that since $V_T$ is averaged over all the member stars, it reflects the net global rotation of each galaxy, and more complex patterns, such as changes in the rotation with radius, require the analysis of the rotation profiles (Section~\ref{sec:profiles}).

In our analysis, we neglected the impact of the small-scale systematics of \textit{Gaia} DR4, since their amplitude is  very small  (see Section~\ref{sec:kinematics}). To verify the impact of this choice, we repeated the full analysis simulating them in each iteration of both the MC and the bootstrap, following the procedure presented in  \citet{VanderMarel2019}, using an amplitude of 13.3\,$\mu$as\,yr$^{-1}$, which yields a root-mean-square consistent with the one reported for \textit{Gaia} DR4 \citep{Hernandez2026}. The resulting global velocities are compatible with those of Table~\ref{tab:summary}, although with larger uncertainties (e.g. $-1.7 \pm 1.0$\,km\,s$^{-1}$ in Fornax). The observed trends remain unchanged. We note, however, that this test is rather conservative, since the amplitude measured by \citet{delPino2026b} on the scale of the galaxies is compatible with zero (Section~\ref{sec:kinematics}).

\citet{MartinezGarcia2021} performed a similar analysis for Carina, Draco, Fornax, Sculptor, Sextans, and Ursa Minor, using \textit{Gaia} EDR3 and an earlier version of \texttt{GetGaia} \citep{delPino2021, GetGaia}. Our global velocities are generally consistent with theirs within $1\sigma$, with uncertainties 2--3 times smaller thanks to the improved astrometry of DR4 and the larger and more robust samples of member stars obtained with \texttt{GetGaia} 2.0. The only discrepancies are found for Carina and Sculptor, for which \citet{MartinezGarcia2021} reported non-negligible rotation in the plane of the sky. Applying our method to their member samples, we recover their results with EDR3 astrometry, while the same stars with DR4 astrometry show no evidence of rotation, in agreement with our results. The discrepancies therefore arise from the astrometry, rather than from the membership selection or the method. The rotation signals of Carina and Sculptor found with EDR3 were most likely produced by its larger uncertainties and small-scale systematics, which are significantly reduced in DR4.

\citet{delPino2026b} also measured the rotation in the plane of the sky of the classical dSphs with \textit{Gaia} DR4, as part of a star-by-star likelihood analysis that fits simultaneously the PMs and line-of-sight velocities of their members and their intrinsic velocity dispersions. They modelled the ordered motions as a solid-body rotation, whose velocity in the plane of the sky at the half-light radius, $v_{\rm rot}$, follows the same sign convention as our $V_T$. For the seven galaxies in common, both measurements agree within $\sim$1.3$\sigma$ of their combined uncertainties, and all their non-zero signals are clockwise. Both studies find the most significant rotation in Fornax, with $v_{\rm rot} = -1.3 \pm 0.4$\,km\,s$^{-1}$, in excellent agreement with our $V_T = -1.7^{+0.4}_{-0.5}$\,km\,s$^{-1}$, and no rotation in Carina, Leo~I, and Ursa Minor. The significance of the signals differs, however, in Draco and Sculptor, where it is higher in \citet{delPino2026b} ($v_{\rm rot} = -1.2 \pm 0.6$ and $-0.8 \pm 0.3$\,km\,s$^{-1}$, respectively), and in Sextans, where it is lower ($v_{\rm rot} = -1.3 \pm 0.9$\,km\,s$^{-1}$). These differences arise from the different quantities measured. In a solid-body rotation, the velocity grows linearly with radius, so $v_{\rm rot}$ is driven by the outer stars, whereas $V_T$ weights each star by its uncertainty only, regardless of its position. As shown by our rotation profiles (Section~\ref{sec:profiles}), the clockwise rotation of Draco and Sculptor is confined to their outskirts, so it dominates the solid-body fit, whereas in our global $V_T$ it is diluted by the inner regions, and possibly partially cancelled by an inner anticlockwise rotation in the case of Sculptor. In Sextans, instead, the rotation is strongest in the inner regions and decreases outwards, so a solid-body model, which assigns the lowest velocities to the inner stars, underestimates it. Rather than an inconsistency, these differences reflect the radial structure of the rotation of these galaxies, which a single global value cannot fully capture and which we examine with the rotation profiles and velocity maps presented in the next section.

\subsection{Rotation profiles and spatially resolved internal kinematics}
\label{sec:profiles}

\begin{figure}
    \centering
    \includegraphics[width=1\linewidth]{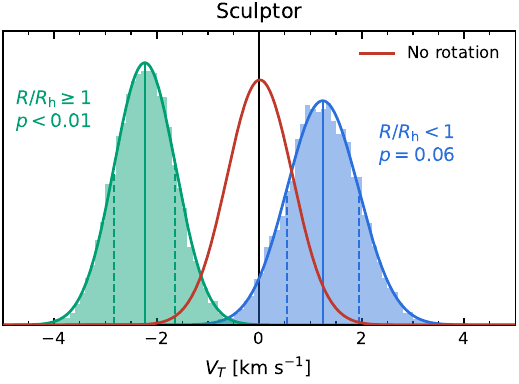}
    \caption{Distribution of $V_T$ for Sculptor inside (blue) and outside (green) its half-light radius. Histograms show the values of $V_T$, solid curves the Gaussians with the same mean and standard deviation, and vertical lines their median (solid) and 16th and 84th percentiles (dashed). The red curve shows the distribution expected without rotation, obtained from the mock samples of both subsamples (Appendix~\ref{app:mocks}), and the black line marks $V_T = 0$. Each distribution is labelled with the fraction $p$ of mocks of its subsample with $|V_T|$ at least as large as the measured one.}
    \label{fig:sculptor}
\end{figure}

We derived the rotation profiles and studied the resolved internal kinematics of the galaxies with the largest samples of member stars ($\geq 1000$), namely Carina, Draco, Fornax, NGC~6822, Sculptor, Sextans, and Ursa Minor. We excluded Leo~I from this analysis because, despite its $\sim$1000 members, its low number of effective stars does not allow its kinematics to be resolved spatially: with the binning schemes described below, the bins would contain less than one effective star each.

To derive the rotation profiles, we divided the member stars of each galaxy into five bins of elliptical radius. Within each galaxy, the bins contain the same number of stars, so that all of them have a similar statistical precision. This number depends on the size of the sample, ranging from $\sim$300 stars per bin in Draco to $\sim$2800 in Fornax. As a result, the inner bins are narrower than the outer ones, where the stellar density is lower. Within each bin, we computed the weighted mean, with weights $w_{T,i} = 1/(\sigma_v^2 + \delta v_{T,i}^2)$, and the median of the tangential velocities $v_{T,i}$ of its stars. The resulting $V_T$ profiles are shown in Figure~\ref{fig:profiles}.

The radial profiles average $V_T$ over all position angles at a given radius, so patterns that vary across the galaxy, such as opposite motions on either side or localized substructures, can cancel out or be diluted. We therefore also mapped the internal kinematics in two dimensions. We applied a Voronoi tessellation (\citealt{Capellari2003, delPino2017b}) to the positions in the plane of the sky of the member stars of each galaxy, in order to obtain cells with similar numbers of stars. The number of stars per cell was chosen individually for each galaxy, from 250 to 1500 depending on the size of the sample, so that every galaxy has at least four cells. In each cell, we computed the weighted-mean velocity in the plane of the sky, together with its significance, $V/\delta V$. The resulting maps are shown in Figure~\ref{fig:maps}.

For Carina, Draco, and Ursa Minor, the rotation profiles show no evidence of rotation: $V_T$ is compatible with zero in most bins, with both the weighted mean and the median, in agreement with the absence of a significant global signal in these galaxies. Non-zero values appear only in a few bins, usually the outermost ones (e.g. in Draco or Carina). The 2D maps of their kinematics in the plane of the sky do not show a coherent rotation pattern either, and the averaged $V_T$ of their cells usually has low significance.

The rotation profiles and the maps of the kinematics in the plane of the sky of Fornax, NGC~6822, Sculptor, and Sextans show signatures of clockwise rotation, in agreement with their global $V_T$, although with different degrees of clarity, depending on the significance of their global rotation signal. In NGC~6822, the weighted mean is non-zero in several bins (3/5), but the median is compatible with zero in the outer ones (2/5), and its map does not show a clear rotation pattern. In Sextans, the weighted-mean profile shows a clear non-zero rotation signal, while the median is compatible with zero in almost all the bins. However, the velocities measured within the Voronoi cells reveal a clear clockwise rotation in Sextans.

Fornax stands out among the galaxies of our sample. Its rotation profile not only shows non-zero values for most of the bins (either measured with the median or weighted mean), but has the shape of a genuine rotation curve: $V_T$ rises steeply from the innermost bin, peaks at $\sim$0.75\,$R_{\rm h}$ with $V_T \simeq$ $-4$\,km\,s$^{-1}$, and then decreases slightly and flattens beyond $R_{\rm h}$, where it remains at $\sim$$-2.5$\,km\,s$^{-1}$. This behaviour, reminiscent of the  curves of rotating galaxies, is mirrored in its map, which shows a coherent clockwise rotation across most cells. To our knowledge, this is the first rotation curve in the plane of the sky resolved for a classical dSph other than Sagittarius.

Sculptor deserves further comment. In its rotation profile (Figure~\ref{fig:profiles}), the weighted-mean profile shows a positive (anticlockwise) $V_T$ in the innermost bins and a negative (clockwise) one in the outermost bins, both incompatible with zero. This suggests that Sculptor may host two components rotating in opposite directions at different radii, whose contributions would nearly cancel out in its global $V_T$ ($-0.6 \pm 0.5$\,km\,s$^{-1}$). The map of the kinematics in the plane of the sky of Sculptor (Figure~\ref{fig:maps}) supports the outer clockwise rotation, with most cells beyond the half-light radius following this pattern. The rotation profile averaged using the median of $V_T$ within bins, in turn, does not confirm the inner signal, being compatible with zero within the half-light radius, but it agrees with the weighted mean in the outer bins, supporting the clockwise rotation of the outer regions of Sculptor.

When we divide the member stars of Sculptor into those inside and outside its half-light radius and apply the procedure described in Section~\ref{sec:kinematics} to each region, we obtain $V_T = 1.2 \pm 0.7$\,km\,s$^{-1}$ for the inner region and $-2.2 \pm 0.6$\,km\,s$^{-1}$ for the outer one. Figure~\ref{fig:sculptor} compares the distributions of $V_T$ of both regions over the bootstrap iterations with the distribution obtained from mock samples without rotation (Appendix~\ref{app:mocks}). While the latter is centred on zero, as expected for a non-rotating system, the measured distributions are shifted towards positive values in the inner region ($p = 0.06$) and towards negative values in the outer one ($p = 0.002$), where it barely overlaps with that of the mocks. The rotation of the outer regions is therefore significant at the 3.7$\sigma$ level ($\sim$3.4$\sigma$ including the small-scale systematics), whereas the inner signal is at the 1.8$\sigma$ level. This suggests the presence of counter-rotation in Sculptor. Given the lower significance of the inner signal, however, we cannot fully exclude that the inner regions follow the rotation of the outer ones, as would be expected from a slowly rising rotation curve.

This possible radial change in the sense of rotation could be related to the kinematically-distinct populations long suggested in Sculptor: a centrally-concentrated, metal-rich component that is kinematically colder than a more extended, metal-poor one \citep{Tolstoy2004, Battaglia2008a, Arroyo-Polonio2024}. Using line-of-sight velocities, \citet{Zhu2016} found that these two populations are counter-rotating, and \citet{Arroyo-Polonio2024} also found hints of rotation along the line of sight, although their Bayesian analysis did not favour models including it. Independent evidence of rotation in the outer regions of Sculptor comes from \citet{Vitral2025}, who detected rotation from line-of-sight velocities beyond the half-light radius. Kinematically-decoupled and counter-rotating components have been found in early-type galaxies \citep[e.g.][]{McDermid2006, Krajnovic2011}, and have also been detected in dwarf ellipticals \citep{DeRijcke2004, Geha2005, Thomas2006, Toloba2014}, where they have been attributed to the accretion of satellites or gas, or to flyby interactions with massive galaxies. Although these systems are more massive than Sculptor, they show that such configurations are not unusual. 

We also verified the robustness of the profiles and maps presented in this section. First, as for the global velocities (Section~\ref{sec:kinematics}), we repeated their derivation simulating the small-scale systematics of DR4 following the procedure of \citet{VanderMarel2019}. Second, we applied an iterative $3\sigma$ clipping to the velocities of the stars of each bin and cell. In both cases, the resulting profiles and maps are compatible with those of Figs.~\ref{fig:profiles} and \ref{fig:maps}, and the features discussed above remain the same.

The results presented in this section improve substantially on those of \citet{MartinezGarcia2021}, whose rotation profiles, based on \textit{Gaia} EDR3, only hinted at a marginal rotation signal, although their Voronoi map of Fornax already showed a coherent rotation pattern. With DR4, this pattern appears as a rotation curve resolved in radius. \textit{Gaia} Data Release 5, with a time baseline almost twice as long, will improve the precision of the PMs by a factor of $\sim$2.5, which should confirm or rule out the tentative signals presented here and extend this analysis to more dwarf galaxies.

\subsection{Rotation and  intrinsic shape}
\label{sec:shape}
\begin{figure}
    \centering
    \includegraphics[width=\linewidth]{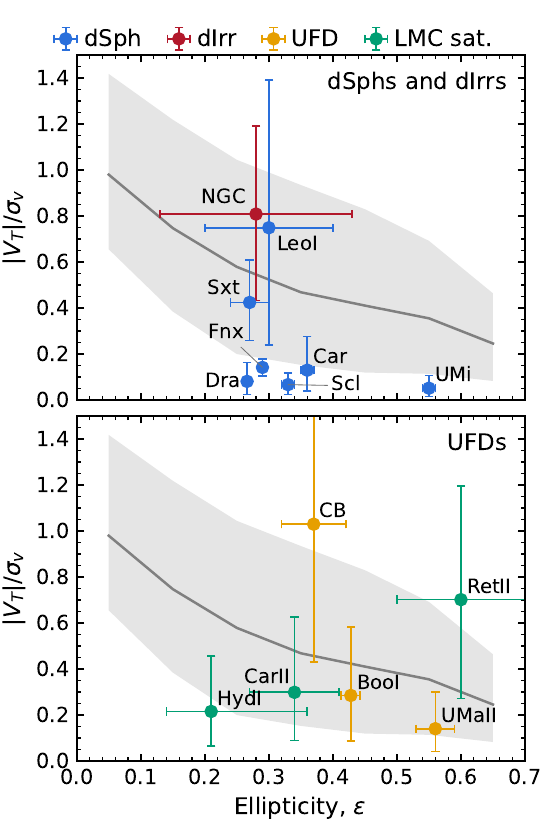}
    \caption{Ratio $|V_T|/\sigma_v$, as a function of ellipticity, for the dSphs and the dIrr (top) and the UFDs (bottom). The grey line and shaded band show the median and the 16th--84th percentiles predicted for a population of oblate isotropic rotators viewed at random orientations (Appendix~\ref{app:oblate}). Each galaxy is labelled with an abbreviation of its name.}
    \label{fig:vt_sigma_ellipticity}
\end{figure}

We explored whether the internal rotation of the MW satellites, or its absence, could be related to the internal properties of the dwarfs. Figure~\ref{fig:vt_sigma_ellipticity} shows the ratio $|V_T|/\sigma_v$ against the projected ellipticity, separately for the dSphs and dIrrs (top) and for the UFDs (bottom).  The ratio $|V_T|/\sigma_v$ and its uncertainties are the median and the 16th and 84th percentiles of its distribution over $10^4$ random draws of $V_T$ and $\sigma_v$ from their uncertainties (see Table~\ref{tab:summary}), and the ellipticities are taken from the LVDB.

If rotation shaped the geometry of these galaxies, a relation between $|V_T|/\sigma_v$ and ellipticity would be expected. However, the exact sense of this relation is not immediately obvious. For an oblate rotator, the rotation in the plane of the sky is largest when the rotation axis is close to the line of sight, in which case the galaxy appears rounder. However, galaxies that appear flatter in projection tend to also be flatter intrinsically, and therefore have more rotation intrinsically (so as to support their shape). In Appendix~\ref{app:oblate} we generalize the arguments of \citet{Binney1978} based on the tensor virial theorem to quantitatively predict the relation between $|V_T|/\sigma_v$ and ellipticity. The predictions for a population of oblate isotropic rotator models with a realistic distribution of intrinsic axial ratios, viewed from random viewing directions, are overplotted in the panels of Figure~\ref{fig:vt_sigma_ellipticity} (see also Figure~\ref{fig:TVT} in the Appendix). The median for the simulated population increases from $\sim 0.25$ at $\epsilon = 0.7$ to $\sim 1.0$ at $\epsilon = 0.0$. But there is significant scatter at all ellipticities, with typical 68\% confidence intervals for $\epsilon \lesssim 0.5$ of $-0.35$ to $+0.45$ from the median.

The galaxies of our sample fall into three groups in this comparison. First, the dSphs with the most precise measurements of $|V_T|/\sigma_v$, Draco, Fornax, Sculptor, and Ursa Minor, lie below the 16th percentile of the predictions for oblate isotropic rotators, and Carina also lies below them, although its uncertainties reach the shaded area. The rotation of these galaxies as a group thus seems insufficient to explain their flattening, in agreement with \citet{Wheeler2017}, who found that most dSphs lie below the predictions of \citet{Binney1978} for line-of-sight rotation, although Fornax and Sculptor show that pressure-supported dSphs can still host some ordered motions. Second, Sextans and NGC~6822, whose values of $|V_T|/\sigma_v$ exceed the highest ones that noise alone produces in our mock samples (95th percentile; Appendix~\ref{app:mocks}), lie close to the median and in the upper half of the predictions, respectively, so their rotation in the plane of the sky alone is compatible with their flattening being driven by rotation. Finally, the values of Leo~I and of the UFDs, including those of Coma Berenices and Reticulum~II, which lie above the predictions, are below these noise limits, which reach 0.6--1.3  in these galaxies (see Table~\ref{tab:mocks}), so it cannot be established whether rotation contributes to their flattening.

A limitation of this comparison is that $|V_T|$ only captures the component of the rotation in the plane of the sky, which depends on the unknown inclination of each galaxy: a low value of $|V_T|/\sigma_v$ for any individual galaxy could also correspond to a galaxy rotating about an axis close to the plane of the sky. This ambiguity can be reduced by combining $V_T$ with the rotation along the line of sight.

\begin{figure}
    \centering
    \includegraphics[width=\linewidth]{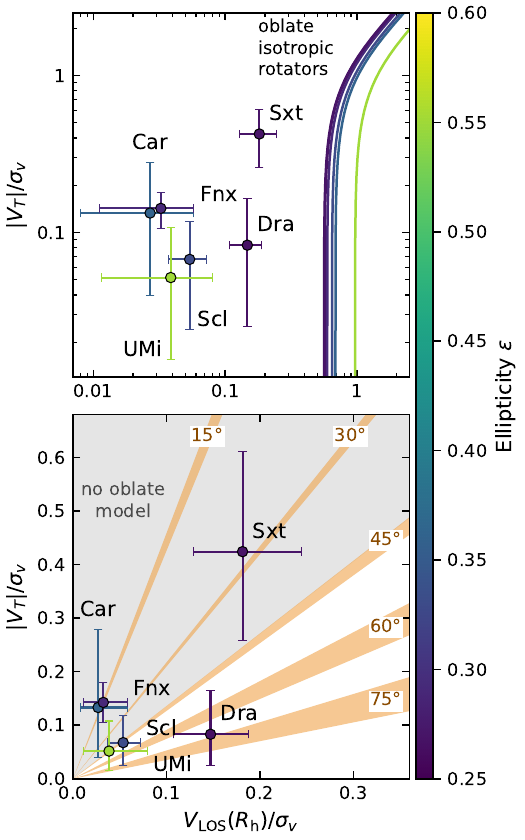}
    \caption{Rotation of the classical dSphs in the plane of the sky, $|V_T|/\sigma_v$, as a function of their rotation along the line of sight, $V_{\rm LOS}(R_{\rm h})/\sigma_v$, derived from the gradients of \citet{delPino2026b} along the photometric major axis. Points show the medians, coloured by ellipticity, and error bars the 16th and 84th percentiles. The oblate models of Appendix~\ref{app:oblate} are shown for comparison, with $V_{\rm maj}/\sigma$ and $\langle v_{\phi'}\rangle/\sigma$ on the horizontal and vertical axes, respectively. Top: each curve shows where a galaxy would lie if it were an oblate isotropic rotator with its observed ellipticity (same colour), for all the inclinations compatible with it. Bottom: each orange band shows the ratio between both velocities predicted for a fixed inclination (Eq.~\ref{eq:gammazeta}), regardless of the rotation speed; its width corresponds to intrinsic axial ratios $q_t=0.3$--$0.9$. The grey region cannot be reached by any oblate model with the ellipticity of these galaxies. The bands do not take into account the ellipticity of each galaxy or the uncertainties, unlike the inclinations of Table~\ref{tab:incl}, so both can differ. Leo~I is not shown because of its large uncertainty in $|V_T|/\sigma_v$. Each galaxy is labelled with an abbreviation of its name.}
    \label{fig:incl}
\end{figure}

We attempted this for the classical dSphs, using the line-of-sight velocity gradients measured in \citet{delPino2026b}. The two components cannot be combined directly, since $V_T$ is an average over all position angles, whereas the line-of-sight rotation of an oblate galaxy is measured along its projected major axis. We therefore compared each of them with the prediction of the oblate models of Appendix~\ref{app:oblate}: $V_T/\sigma_v$ with the mean azimuthal velocity in the plane of the sky, $\langle v_{\phi'}\rangle/\sigma$, and $V_{\rm LOS}(R_{\rm h})/\sigma_v$ with the density-weighted line-of-sight velocity on the major axis, $V_{\rm maj}/\sigma$. Here, $V_{\rm LOS}(R_{\rm h})$ is the component of the gradient along the photometric major axis multiplied by $R_{\rm h}$, an approximation to $V_{\rm maj}$, which we discuss below. Both components are shown in Figure~\ref{fig:incl}, and Table~\ref{tab:incl} lists the intrinsic axial ratio, $q_t$, the inclination, $i$, and the intrinsic rotation in the equatorial plane, $V_e/\sigma$, derived for each galaxy as described in Appendix~\ref{app:oblate}.

All the galaxies lie far from the predictions for oblate isotropic rotators with their same ellipticity (top panel of Figure~\ref{fig:incl}). The median values of their intrinsic rotation are only 0.03--0.24 times that of an isotropic rotator with the same intrinsic axial ratio, with 97.5\% upper limits below 0.52 in all cases. This includes Sextans, whose rotation in the plane of the sky alone was compatible with its flattening. A first-order Taylor expansion of equation~(\ref{eq:TVT}) around $q_t = 1$ implies that $1-q_t \propto (V_e/\sigma)^2$. A galaxy rotating at a fraction $f_{\rm iso}$ of the speed of an isotropic rotator therefore owes a fraction $\sim$$f_{\rm iso}^2$ of its flattening to rotation. Rotation could thus account for at most about a quarter of the flattening of Sextans, and less than 15\% in the other galaxies. Therefore, if these galaxies are oblate, rotation alone cannot explain their shapes, which require anisotropic velocity dispersions. This is consistent with the larger PM dispersions along the major axis found by \citet{delPino2026b} in Fornax, Sculptor, and Ursa Minor.

In contrast, the inclinations are poorly constrained (bottom panel of Figure~\ref{fig:incl}). In an oblate model, the ratio between both components, $\langle v_{\phi'}\rangle/V_{\rm maj} = \gamma(q_t,i)/\zeta(q_t,i)$ (Eq.~\ref{eq:gammazeta}), does not depend on the rotation speed and increases towards face-on orientations, so it traces the inclination (orange bands). The ellipticity provides a second constraint: since a galaxy seen face-on would appear round, one with an apparent ellipticity $\epsilon$ must satisfy $\cos i \leq 1-\epsilon$. The inclinations of Table~\ref{tab:incl} combine both constraints with the measurement uncertainties, and can therefore differ from those suggested by the bands alone.

The minimum inclination also implies a maximum value for the ratio between both components, which no oblate model can exceed. The measured $|V_T|/V_{\rm LOS}(R_{\rm h})$ of Fornax and Sextans (4.4 and 2.3) are above their maximum values (1.28 and 1.34), which could indicate that their rotation axis is misaligned with their short axis, or that they are triaxial. However, the excess is only of 2.0$\sigma$ and 1.0$\sigma$ confidence, respectively, and the line-of-sight gradient of Fornax is itself significant at less than 2$\sigma$. Both galaxies are thus still compatible with an oblate shape, although Fornax only marginally.

We also note that the models assume a rotation velocity that is constant with radius, whereas the line-of-sight velocity gradients of \citet{delPino2026b} assume that this velocity increases linearly across the galaxy, as in a solid-body rotation. If the rotation is flat, the gradient derived in this way depends on the radial extent of the sample, so that $V_{\rm LOS}(R_{\rm h})$ only approximates $V_{\rm maj}$. For a Plummer distribution of stars extending to $\sim$2--3\,$R_{\rm h}$, as the spectroscopic samples of \citet{delPino2026b} do, $V_{\rm LOS}(R_{\rm h})$ is about 0.7--0.9 times $V_{\rm maj}$. In the least favourable case, the upper limit of Sextans rises from 0.52 to 0.73 times the rotation of an isotropic rotator, so that rotation could account for up to about half of its flattening, but still not for all of it. If the velocity were instead averaged along the major axis, assuming a Plummer profile, it would be 0.64 times $V_{\rm LOS}(R_{\rm h})$; the upper limits would be lower, and the excess of Fornax would increase to 2.7$\sigma$. Our conclusions on the rotation support do not depend on this choice, but those on the shape of Fornax do.

Finally, the observed rotation does not necessarily reflect the rotation of an oblate system around its short axis. It could also arise from a prolate or triaxial system rotating around its long axis. This so-called prolate rotation has been found in Andromeda~II \citep{Ho2012, delPino2017b} and Phoenix \citep{Kacharov2017}. For this rotation to be seen in the plane of the sky, the long axis would need to lie close to the line of sight, and the observed ellipticities would then require a triaxial rather than a prolate shape. In this case, the projected ellipticity would reflect the two shorter axes and would not be related to the rotation as in our oblate models, so the constraints on $f_{\rm iso}$ derived above would not apply. Dynamical models that fit the line-of-sight and plane-of-sky data simultaneously are needed to more accurately determine the intrinsic shapes and orientations of these galaxies.

\begin{table}
\caption{Intrinsic rotation of the classical dSphs from oblate models.}
\label{tab:incl}
\centering
\footnotesize
\renewcommand{\arraystretch}{1.4}
\setlength{\tabcolsep}{2.4pt}
\begin{tabular}{@{}lcccccc@{}}
\toprule
Galaxy & $V_{\rm LOS}(R_{\rm h})$ & $q_t$ & $i$ & $V_e/\sigma$ & $f_{\rm iso}$ & $f_{\rm iso}^{97.5}$ \\[-4pt]
 & (km\,s$^{-1}$) & & (deg) & & & \\
 (1) & (2) & (3) & (4) & (5) & (6) & (7) \\
\midrule
Carina & $0.06\pm0.25$ & $0.5^{+0.1}_{-0.2}$ & $65^{+16}_{-11}$ & $0.04^{+0.05}_{-0.03}$ & $0.03^{+0.04}_{-0.02}$ & 0.13 \\
Draco & $1.41\pm0.38$ & $0.7^{+0.1}_{-0.2}$ & $67^{+16}_{-16}$ & $0.23^{+0.06}_{-0.06}$ & $0.22^{+0.08}_{-0.08}$ & 0.37 \\
Fornax & $0.39\pm0.31$ & $0.4^{+0.2}_{-0.1}$ & $50^{+7}_{-3}$ & $0.11^{+0.04}_{-0.04}$ & $0.07^{+0.03}_{-0.02}$ & 0.14 \\
Sculptor & $0.50\pm0.15$ & $0.5^{+0.1}_{-0.2}$ & $62^{+17}_{-10}$ & $0.09^{+0.03}_{-0.03}$ & $0.07^{+0.03}_{-0.03}$ & 0.13 \\
Sextans & $1.44\pm0.38$ & $0.5^{+0.2}_{-0.2}$ & $50^{+12}_{-6}$ & $0.36^{+0.12}_{-0.10}$ & $0.24^{+0.12}_{-0.08}$ & 0.52 \\
Ursa Minor & $0.26\pm0.42$ & $0.4^{+0.1}_{-0.1}$ & $76^{+9}_{-8}$ & $0.06^{+0.06}_{-0.04}$ & $0.03^{+0.04}_{-0.02}$ & 0.11 \\
\bottomrule
\end{tabular}
\tablefoot{Intrinsic shapes and rotation of the classical dSphs derived from the oblate models (Appendix~\ref{app:oblate}). Columns: (1) galaxy name; (2) absolute value of the line-of-sight rotation velocity at $R_{\rm h}$ along the major axis, from the velocity gradients of \citet{delPino2026b}; (3) intrinsic axial ratio; (4) inclination ($0^\circ$ is face-on); (5) ratio between the rotation velocity in the equatorial plane and the velocity dispersion; (6) ratio between $V_e/\sigma$ and the value expected for an oblate isotropic rotator with the same $q_t$ (Eq.~\ref{eq:TVT}); (7) 97.5th percentile of $f_{\rm iso}$, adopted as an upper limit.}
\end{table}

\subsection{Rotation and interaction with the MW}
\label{ref:interactionmw}
\begin{figure}
    \centering
    \includegraphics[width=\linewidth]{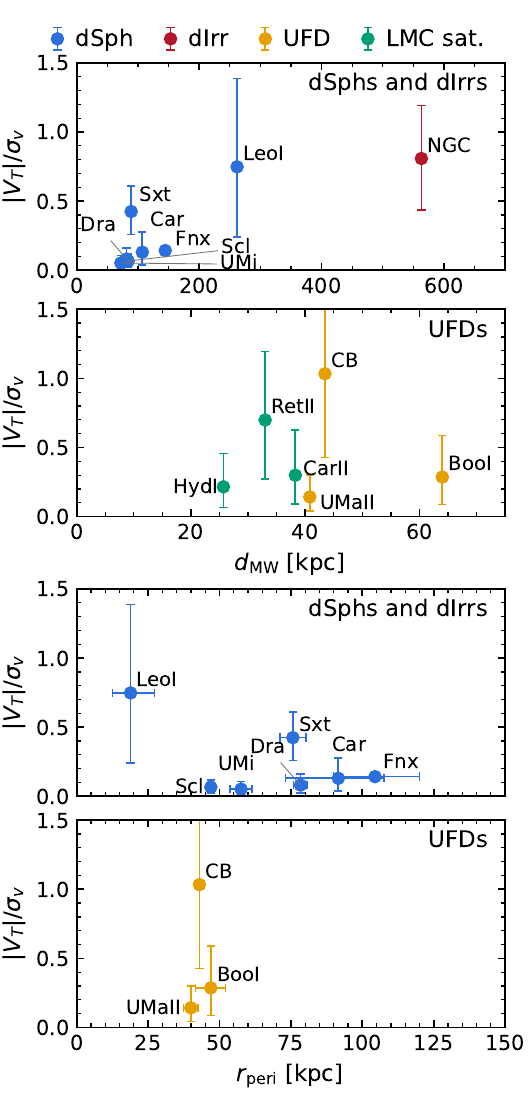}
    \caption{Ratio $|V_T|/\sigma_v$, as a function of the current Galactocentric distance (first and second panels, from top to bottom) and of the pericentric distance with respect to the MW (third and fourth panels), separated in dSphs and dIrr, and UFDs, as in Figure~\ref{fig:vt_sigma_ellipticity}. The potential LMC satellites are shown with their own colour and are not included in the pericentre panels, since their orbits are dominated by the LMC. NGC~6822 is not included in them either, since the reconstruction of its orbit would require considering the potential of M31.}
    \label{fig:vt_sigma_distperi}
\end{figure}

Finally, we explored whether the internal rotation of the dwarfs could be related to their present or past interaction with the MW. Figure~\ref{fig:vt_sigma_distperi} shows the ratio $|V_T|/\sigma_v$ as a function of the current Galactocentric distance of the dwarfs and of the distance to the MW at their most recent pericentre.
To obtain the pericentres, we integrated the orbits over the last 5\,Gyr following the procedure of \citet{MartinezGarcia2026}, using the QSO-corrected PMs of \citet{delPino2026b} and the L2M10 potential of \citet{Vasiliev2024}, which consists of a $10^{12}\,M_\odot$ MW interacting with a $2\times10^{11}\,M_\odot$ LMC. The resulting orbital parameters are listed in Appendix~\ref{app:orbits}, and the orbits are shown in Figure~\ref{fig:orbits}. In Figure~\ref{fig:vt_sigma_distperi} we do not show pericentres for the potential LMC satellites (Carina~II, Hydrus~I, and Reticulum~II), since their orbits are dominated by the LMC, with which they move along its orbit around the MW, nor for NGC~6822. NGC~6822 lies well beyond the MW virial radius, so the reconstruction of its orbit would require including the potential of M31, which is beyond the scope of this work.
 
Owing to their low masses, dwarf galaxies are expected to be strongly affected by their environment. Models show that dwarfs orbiting a massive host can be tidally shocked during pericentric passages, which progressively reduces their rotation and can transform rotation-supported systems into pressure-supported dSphs \citep{Mayer2010, Kazantzidis2011, Lokas2014, Lokas2015, MartinezGarcia2023b}. Galaxies that have interacted more strongly with the MW should therefore show lower $|V_T|/\sigma_v$.

We find a correlation between $|V_T|/\sigma_v$ and the current Galactocentric distance (see Figure~\ref{fig:vt_sigma_distperi}, top panel) for the dSphs and the dIrr (Spearman $p = 0.002$), which becomes marginal once the uncertainties are taken into account through a MC resampling (recomputing the correlation over $10^4$ realisations in which all the values are drawn from their uncertainties; median $p = 0.06$). This correlation is driven by the two most distant galaxies, Leo~I and NGC~6822, which show the largest values, but whose large uncertainties make them compatible with the rest; without them, it is no longer significant (median $p = 0.27$). For the UFDs, we find no correlation with the current distance to the MW (median $p = 0.62$). However, the  distance is only an indirect proxy for the strength of the interaction, since a galaxy observed far from the MW may have had a close pericentric passage (see Figure~\ref{fig:vt_sigma_distperi}, lower panels). The pericentre distance is a more direct measure, but we find no significant correlation with it either for the dSphs and dIrrs (median $p = 0.76$, or $0.40$ without Leo~I, whose $|V_T|/\sigma_v$ ratio is mostly driven by noise), whereas for the UFDs only three galaxies remain once the potential LMC satellites are excluded, too few to test any correlation. Restricting the sample to the dSphs with the most precise values of $|V_T|/\sigma_v$ (Carina, Draco, Fornax, Sculptor, and Ursa Minor), $|V_T|/\sigma_v$ seems to increase with both the current and the pericentre distances. However, this trend is not significant once the uncertainties are considered (median $p = 0.29$ in both cases), and also, the number of galaxies is too small to draw any strong conclusion.

The absence of a clear trend suggests that either the interaction with the MW had little impact on the rotation of these galaxies, or that it reduced it with similar efficiency in all of them, for example after several orbits. Alternatively, these galaxies may have had little rotation to begin with, since low values of $v/\sigma$ are also found in LG dwarfs of similar luminosity that are isolated from the MW and M31 (e.g. \citealt{Wheeler2017}). Moreover, the effect of the interaction with the MW does not depend on the pericentre alone, but also on the number of passages, the orientation of the orbit, and the properties of each dwarf, and we only measure the rotation in the plane of the sky. In addition, tidal interactions do not only erase the primordial rotation of the dwarfs, but can also induce rotation signals (\citealt{MartinezGarcia2023b}), and tidal tails can produce rotation and even counter-rotation. This could be a plausible scenario for Leo~I, whose small pericentre (Table~\ref{tab:orbits_MW}) makes it likely to have developed tails, which have been proposed to explain the reversal of its line-of-sight rotation with radius \citep{Lokas2008}. Remnant and tidally-induced rotation would thus have different effects on the observed $|V_T|/\sigma_v$, so with the present uncertainties only a strong dependence on the orbital history would be detectable. Our results agree with those of \citet{Wheeler2017}, who found no strong trend between rotation support and distance to the host from line-of-sight kinematics. The more precise PMs of future \textit{Gaia} releases will allow these dependences to be tested in more detail.

\section{Conclusions}
\label{sec:conclusions}

We analysed the internal kinematics in the plane of the sky of dwarf galaxies in the vicinity of the MW, using the astrometry of \textit{Gaia} DR4. We selected the member stars of the dwarfs within 600\,kpc of the MW with \texttt{GetGaia}~2.0 \citep{delPino2026} and, for those with at least 2 effective stars (Section~\ref{sec:kinematics}), we derived their global radial ($V_R$) and tangential ($V_T$) velocity components in the plane of the sky. Our final sample, restricted to the galaxies whose uncertainties in $V_R$ and $V_T$ are below their velocity dispersion, comprises 14 dwarfs: seven classical dSphs (Carina, Draco, Fornax, Leo~I, Sculptor, Sextans, and Ursa Minor), six UFDs (Bo\"otes~I, Carina~II, Coma Berenices, Hydrus~I, Reticulum~II, and Ursa Major~II), and the dIrr NGC~6822. Our main results are the following:

\begin{itemize}
    \item None of the galaxies shows significant expansion or contraction in the plane of the sky. The largest deviation from zero is that of Bo\"otes~I ($V_R = -2.3^{+1.8}_{-1.9}$\,km\,s$^{-1}$, $\sim$1.3$\sigma$), and the analysis with mock galaxies confirm that all the measured values of $V_R$ are compatible with noise.
    \item Fornax shows the most significant rotation in the plane of the sky, $V_T = -1.7^{+0.4}_{-0.5}$\,km\,s$^{-1}$ ($\sim$4$\sigma$; $\sim$3$\sigma$ including the small-scale systematics of DR4). Some level of rotation is also detected in Sextans and NGC 6822 ($\sim$2.6 and 2.2$\sigma$, $p = 0.01$ and 0.03), whereas the signals of Coma Berenices, Reticulum~II, and Sculptor are only marginal ($p = 0.11$--0.17). Their median $|V_T|$, $\sim$0.7\,km\,s$^{-1}$, is comparable to that predicted for MW dSph analogues in TNG50 \citep{MartinezGarcia2023b}.
    \item The rotation profile of Fornax resembles a genuine rotation curve, peaking at $\sim$4\,km\,s$^{-1}$ at $\sim$0.75\,$R_{\rm h}$ and flattening at $\sim$2.5\,km\,s$^{-1}$ beyond $R_{\rm h}$, and its map shows a coherent clockwise rotation. Beyond its half-light radius, Sculptor shows a clear clockwise rotation (3.7$\sigma$). Within it, there are hints of an anticlockwise rotation (1.8$\sigma$), which would imply counter-rotation between both regions.
    \item The dSphs with the most precise values of $|V_T|/\sigma_v$ (Draco, Fornax, Sculptor, and Ursa Minor) lie below the 16th percentile of the predictions for a population of oblate isotropic rotators, in agreement with line-of-sight studies \citep{Wheeler2017}. For Leo~I and the UFDs, the uncertainties are too large to establish whether rotation contributes to their flattening.
    \item Combining our plane-of-sky rotation with the line-of-sight velocity gradients of \citet{delPino2026b}, we derived the intrinsic rotation of six classical dSphs (all except Leo~I). It is 0.03--0.24 times (median values) that of an oblate isotropic rotator with the same intrinsic axial ratio, and below 0.52 times in all cases (97.5\% upper limits), so rotation accounts for at most about a quarter of their flattening. If these galaxies are oblate, their shapes are therefore supported by anisotropic velocity dispersions, as also suggested by their larger PM dispersions along the major axis \citep{delPino2026b}. Their inclinations remain poorly constrained. The ratio between both components of the rotation of Fornax exceeds the maximum of an oblate model by 2.0$\sigma$, which could indicate a misaligned rotation axis or a triaxial shape.
    \item We find no significant correlation of $|V_T|/\sigma_v$ with the current Galactocentric distance or the pericentric distance of the dwarfs. Tidal interactions with the MW can erase their primordial rotation but also induce new rotation signals, so only a strong dependence on the orbital history would be detectable with the present uncertainties.
\end{itemize}

These results take the astrometry of \textit{Gaia} to the limit of its current capabilities in the satellites of the MW. With a time baseline almost twice as long, \textit{Gaia} DR5 will improve the precision of the PMs by a factor of $\sim$2.5, which will confirm or rule out the weaker signals reported here and extend this analysis to fainter and more distant systems. 

\begin{acknowledgements}
A. M. Martínez-García and A. del Pino received financial support from the Spanish Ministry of Science and Innovation project PID2024-155572NB-C22 (MICIU/AEI/10.13039/501100011033, FEDER, EU), the RyC-MAX grant 20245MAX008 (CSIC) and the \emph{Severo Ochoa} grant CEX2021-001131-S (MICIU/AEI/10.13039/501100011033). A. del Pino received financial support from Ram\'on y Cajal fellowship RYC2022-038448-I (MICIU/AEI/10.13039/501100011033, co-funded by the European Social Fund Plus), and from grant CNS2025-166660. G. Battaglia acknowledges support from the Agencia Estatal de Investigación del Ministerio de Ciencia, Innovación
y Universidades (MCIU/AEI) under grant ‘En la frontera de la arqueología galáctica: evolución de la materia luminosa y oscura de la Vía Láctea y las galaxias enanas del Grupo Local en la era de Gaia’ (FOGALERA) and the European Regional Development Fund (ERDF) with reference PID2023-150319NB-C21/10.13039/50110001103. This work is part of grant CEX2025-001609-S, awarded to the Instituto de Astrofísica de Canarias under the Severo Ochoa Centre of Excellence program and funded by
MICIU/AEI/10.13039/501100011033. G. F. Thomas acknowledges support from the Agencia Estatal de Investigaci\'on del Ministerio de Ciencia e Innovaci\'on (AEI-MCIN) under grant number PID2023-150319NB-C21 and the grant RYC2024-051016-I funded by MCIN/AEI/10.13039/501100011033 and by the European Social Fund Plus.
This project is part of the HSTPROMO (High-resolution Space Telescope
PROper MOtion) Collaboration (\url{https://
www.stsci.edu/~marel/hstpromo.html}), a set of projects aimed at
improving our dynamical understanding of stars, clusters, and galaxies
in the nearby Universe through measurement and interpretation of PMs
from HST, Gaia, JWST, Roman and other space observatories. We thank
the collaboration members for the sharing of their ideas and software.
This work has made use of data from the European Space Agency (ESA) mission Gaia (https://www.cosmos.esa.int/gaia), processed by the Gaia Data Processing and Analysis Consortium (DPAC, https://www.cosmos.esa.int/web/gaia/dpac/consortium). Funding for the DPAC has been provided by national institutions, in particular the institutions participating in the Gaia Multilateral Agreement.
A. M. Martínez-García thanks A. Almeida for her support and discussions on this work.
\end{acknowledgements}

\bibliographystyle{aa}
\bibliography{biblio.bib, lvdb_references.bib}

\begin{appendix}
\onecolumn
\nolinenumbers
\section{References from the LVDB}
\label{app:LVDBreferences}
\small
\begin{longtable}{lcccc}
\caption{Original references of the LVDB values adopted for each galaxy}\label{tab:lvdb_references} \\
\toprule
Galaxy & Position and structure & Distance & Systemic PM & Systemic $v_{\rm los}$ \\
(1) & (2) & (3) & (4) & (5) \\
\midrule
\endfirsthead
\multicolumn{5}{l}{\tablename~\thetable{} (continued)} \\
\toprule
Galaxy & Position and structure & Distance & Systemic PM & Systemic $v_{\rm los}$ \\
(1) & (2) & (3) & (4) & (5) \\
\midrule
\endhead
\bottomrule
\endfoot
\bottomrule
\multicolumn{5}{@{}p{\linewidth}@{}}{\footnotesize \textbf{Notes.} Columns: (1) galaxy; references for (2) the position on the sky and structural parameters (half-light radius, ellipticity, and position angle), (3) the distance, (4) the systemic PM, and (5) the systemic line-of-sight velocity, as compiled in version 1.1.2 of the LVDB \citep{PaceLVDB}. Dashes indicate quantities not listed in the LVDB.} \\
\endlastfoot
AGC 268071 & -- & \citet{Rhode2023AJ....166..113R} & -- & \citet{Rhode2023AJ....166..113R} \\
And. XVI & \citet{Martin2016ApJ...833..167M} & \citet{MartinezVazquez2017ApJ...850..137M} & -- & \citet{Tollerud2012ApJ...752...45T} \\
Antlia II & \citet{Ji2021ApJ...921...32J} & \citet{Vivas2022ApJ...926...78V} & \citet{Pace2022} & \citet{Ji2021ApJ...921...32J} \\
Aquarius II & \citet{Torrealba2016MNRAS.463..712T} & \citet{Torrealba2016MNRAS.463..712T} & \citet{Pace2022} & \citet{Bruce2023ApJ...950..167B} \\
Aquarius III & \citet{Cerny2025ApJ...979..164C} & \citet{Cerny2025ApJ...979..164C} & \citet{Cerny2025ApJ...979..164C} & \citet{Cerny2025ApJ...979..164C} \\
Aquarius IV & \citet{Cerny2026RNAAS..10..239C} & \citet{Cerny2026RNAAS..10..239C} & -- & -- \\
Bo\"{o}tes I & \citet{Sato2026arXiv260916476S} & \citet{DallOra2006ApJ...653L.109D} & \citet{Pace2022} & \citet{Sandford2026ApJ...998...47S} \\
Bootes II & \citet{Munoz2018ApJ...860...66M} & \citet{Walsh2008ApJ...688..245W} & \citet{Pace2022} & \citet{Geha2026ApJ...999..140G} \\
Bootes III & \citet{Moskowitz2020ApJ...892...27M} & \citet{Li2026arXiv260707803L} & \citet{Pace2022} & \citet{Li2026arXiv260707803L} \\
Bootes IV & \citet{Homma2019PASJ...71...94H} & \citet{Homma2019PASJ...71...94H} & \citet{Pace2022} & -- \\
Bootes V & \citet{Cerny2023ApJ...953....1C} & \citet{Cerny2023ApJ...953....1C} & \citet{Cerny2026arXiv261007182C} & \citet{Cerny2026arXiv261007182C} \\
C. Venatici I & \citet{Munoz2018ApJ...860...66M} & \citet{Kuehn2008ApJ...674L..81K} & \citet{Pace2022} & \citet{Geha2026ApJ...999..140G} \\
C. Venatici II & \citet{Munoz2018ApJ...860...66M} & \citet{Greco2008ApJ...675L..73G} & \citet{Pace2022} & \citet{Geha2026ApJ...999..140G} \\
Carina & \citet{Munoz2018ApJ...860...66M} & \citet{Karczmarek2015AJ....150...90K} & \citet{Pace2022} & \citet{Walker2009AJ....137.3100W} \\
Carina II & \citet{Torrealba2018MNRAS.475.5085T} & \citet{Torrealba2018MNRAS.475.5085T} & \citet{Pace2022} & \citet{Li2018ApJ...857..145L} \\
Carina III & \citet{Torrealba2018MNRAS.475.5085T} & \citet{Torrealba2018MNRAS.475.5085T} & \citet{Pace2022} & \citet{Li2018ApJ...857..145L} \\
Carina IV & \citet{Tan2026ApJ..1000...46T} & \citet{Tan2026ApJ..1000...46T} & \citet{Tan2026ApJ..1000...46T} & -- \\
Cassiopeia II & \citet{Martin2016ApJ...833..167M} & \citet{Savino2022ApJ...938..101S} & -- & \citet{Collins2013ApJ...768..172C} \\
Centaurus I & \citet{Casey2025ApJ...984..148C} & \citet{MartinezVazquez2021AJ....162..253M} & \citet{Heiger2024ApJ...961..234H} & \citet{Heiger2024ApJ...961..234H} \\
Cetus II & \citet{DrlicaWagner2015ApJ...813..109D} & \citet{DrlicaWagner2015ApJ...813..109D} & \citet{Pace2022} & -- \\
Cetus III & \citet{Homma2018PASJ...70S..18H} & \citet{Homma2024PASJ...76..733H} & -- & \citet{Geha2026ApJ...999..140G} \\
Columba I & \citet{Carlin2017AJ....154..267C} & \citet{Carlin2017AJ....154..267C} & \citet{Pace2022} & \citet{Geha2026ApJ...999..140G} \\
C. Berenices & \citet{Munoz2018ApJ...860...66M} & \citet{Musella2009ApJ...695L..83M} & \citet{Pace2022} & \citet{Geha2026ApJ...999..140G} \\
Crater II & \citet{Torrealba2016MNRAS.459.2370T} & \citet{Vivas2020MNRAS.492.1061V} & \citet{Pace2022} & \citet{Ji2021ApJ...921...32J} \\
DELVE 2 & \citet{Cerny2021ApJ...910...18C} & \citet{Cerny2021ApJ...910...18C} & \citet{Cerny2026arXiv261007182C} & \citet{Cerny2026arXiv261007182C} \\
Draco & \citet{Sato2026arXiv260916476S} & \citet{Bhardwaj2024AJ....167..247B} & \citet{Pace2022} & \citet{Geha2026ApJ...999..140G} \\
Draco II & \citet{Longeard2018MNRAS.480.2609L} & \citet{Longeard2018MNRAS.480.2609L} & \citet{Warfield2026ApJ...998....3W} & \citet{Cerny2026arXiv260217652C} \\
Eridanus II & \citet{Crnojevic2016ApJ...824L..14C} & \citet{MartinezVazquez2021MNRAS.508.1064M} & \citet{Pace2022} & \citet{Li2017ApJ...838....8L} \\
Eridanus IV & \citet{Casey2025ApJ...984..148C} & \citet{Cerny2021ApJ...920L..44C} & \citet{Cerny2021ApJ...920L..44C} & \citet{Heiger2024ApJ...961..234H} \\
Fornax & \citet{Wang2019ApJ...881..118W} & \citet{Oakes2022ApJ...929..116O} & \citet{Pace2022} & \citet{Walker2009AJ....137.3100W} \\
Grus I & \citet{Cantu2021ApJ...916...81C} & \citet{MartinezVazquez2019MNRAS.490.2183M} & \citet{Pace2022} & \citet{Chiti2022ApJ...939...41C} \\
Grus II & \citet{Prabhu2026arXiv260625058P} & \citet{MartinezVazquez2019MNRAS.490.2183M} & \citet{Pace2022} & \citet{Simon2020ApJ...892..137S} \\
Hercules & \citet{Munoz2018ApJ...860...66M} & \citet{MutluPakdil2020ApJ...902..106M} & \citet{Pace2022} & \citet{Geha2026ApJ...999..140G} \\
Horologium I & \citet{Richstein2024ApJ...967...72R} & \citet{Koposov2015ApJ...805..130K} & \citet{Pace2022} & \citet{Koposov2015ApJ...811...62K} \\
Horologium II & \citet{Richstein2024ApJ...967...72R} & \citet{Kim2015ApJ...808L..39K} & \citet{Pace2022} & -- \\
Hydra II & \citet{Richstein2024ApJ...967...72R} & \citet{Vivas2016AJ....151..118V} & \citet{Pace2022} & \citet{Geha2026ApJ...999..140G} \\
Hydrus I & \citet{Koposov2018MNRAS.479.5343K} & \citet{Koposov2018MNRAS.479.5343K} & \citet{Pace2022} & \citet{Koposov2018MNRAS.479.5343K} \\
Leo I & \citet{Munoz2018ApJ...860...66M} & \citet{Stetson2014PASP..126..616S} & \citet{Bennet2024ApJ...971...98B} & \citet{Geha2026ApJ...999..140G} \\
Leo II & \citet{Munoz2018ApJ...860...66M} & \citet{Monelli2025AAA...700A.201M} & \citet{Bennet2024ApJ...971...98B} & \citet{Geha2026ApJ...999..140G} \\
Leo IV & \citet{Munoz2018ApJ...860...66M} & \citet{Medina2018ApJ...855...43M} & \citet{Julio2024AAA...687A.212J} & \citet{Geha2026ApJ...999..140G} \\
Leo K & \citet{McQuinn2024ApJ...967..161M} & \citet{McQuinn2024ApJ...967..161M} & -- & -- \\
Leo M & \citet{McQuinn2024ApJ...967..161M} & \citet{McQuinn2024ApJ...967..161M} & -- & -- \\
Leo Minor I & \citet{Cerny2023ApJ...953....1C} & \citet{Cerny2023ApJ...953....1C} & \citet{Cerny2026arXiv261007182C} & \citet{Cerny2026arXiv261007182C} \\
Leo T & \citet{Higgs2021MNRAS.503..176H} & \citet{Higgs2021MNRAS.503..176H} & \citet{Bennet2025ApJ...993..228B} & \citet{Geha2026ApJ...999..140G} \\
Leo V & \citet{Munoz2018ApJ...860...66M} & \citet{Medina2018ApJ...855...43M} & \citet{Julio2024AAA...687A.212J} & \citet{Geha2026ApJ...999..140G} \\
Leo VI & \citet{Tan2025ApJ...979..176T} & \citet{Tan2025ApJ...979..176T} & \citet{Tan2025ApJ...979..176T} & \citet{Tan2025ApJ...979..176T} \\
NGC 6822 & \citet{Higgs2021MNRAS.503..176H} & \citet{Higgs2021MNRAS.503..176H} & \citet{Battaglia2022} & \citet{Kirby2014MNRAS.439.1015K} \\
Pegasus III & \citet{Richstein2022ApJ...933..217R} & \citet{Kim2016ApJ...833...16K} & \citet{Pace2022} & \citet{Geha2026ApJ...999..140G} \\
Pegasus IV & \citet{Cerny2023ApJ...942..111C} & \citet{Cerny2023ApJ...942..111C} & \citet{Cerny2023ApJ...942..111C} & \citet{Geha2026ApJ...999..140G} \\
Phoenix & \citet{Battaglia2012MNRAS.424.1113B} & \citet{Battaglia2012MNRAS.424.1113B} & \citet{Bennet2024ApJ...971...98B} & \citet{Kacharov2017} \\
Phoenix II & \citet{Richstein2024ApJ...967...72R} & \citet{MutluPakdil2018ApJ...863...25M} & \citet{Pace2022} & \citet{Fritz2019AAA...623A.129F} \\
Phoenix III & \citet{Tan2026ApJ..1000...46T} & \citet{Tan2026ApJ..1000...46T} & -- & -- \\
Pictor I & \citet{Moskowitz2020ApJ...892...27M} & \citet{Koposov2015ApJ...805..130K} & \citet{Pace2022} & -- \\
Pictor II & \citet{Pace2025} & \citet{Pace2025} & \citet{Pace2025} & \citet{Pace2025} \\
Pisces II & \citet{Richstein2022ApJ...933..217R} & \citet{Sand2012ApJ...756...79S} & \citet{Pace2022} & \citet{Geha2026ApJ...999..140G} \\
Reticulum II & \citet{MutluPakdil2018ApJ...863...25M} & \citet{MutluPakdil2018ApJ...863...25M} & \citet{Pace2022} & \citet{Walker2015ApJ...808..108W} \\
Reticulum III & \citet{DrlicaWagner2015ApJ...813..109D} & \citet{DrlicaWagner2015ApJ...813..109D} & \citet{Pace2022} & \citet{Fritz2019AAA...623A.129F} \\
Sculptor & \citet{Munoz2018ApJ...860...66M} & \citet{MartinezVazquez2015MNRAS.454.1509M} & \citet{Pace2022} & \citet{Walker2009AJ....137.3100W} \\
Segue 1 & \citet{Munoz2018ApJ...860...66M} & \citet{Belokurov2007ApJ...654..897B} & \citet{Pace2022} & \citet{Geha2026ApJ...999..140G} \\
Segue 2 & \citet{Munoz2018ApJ...860...66M} & \citet{Boettcher2013AJ....146...94B} & \citet{Pace2022} & \citet{Geha2026ApJ...999..140G} \\
Sextans & \citet{Cicuendez2018AAA...609A..53C} & \citet{Lee2009ApJ...703..692L} & \citet{Pace2022} & \citet{Walker2009AJ....137.3100W} \\
Sextans II & \citet{Homma2024PASJ...76..733H} & \citet{Homma2024PASJ...76..733H} & -- & -- \\
Triangulum II & \citet{Carlin2017AJ....154..267C} & \citet{Carlin2017AJ....154..267C} & \citet{Pace2022} & \citet{Buttry2022MNRAS.514.1706B} \\
Tucana II & \citet{Koposov2015ApJ...805..130K} & \citet{Vivas2020ApJS..247...35V} & \citet{Pace2022} & \citet{Chiti2023AJ....165...55C} \\
Tucana III & \citet{MutluPakdil2018ApJ...863...25M} & \citet{MutluPakdil2018ApJ...863...25M} & \citet{Pace2022} & \citet{Simon2017ApJ...838...11S} \\
Tucana IV & \citet{Simon2020ApJ...892..137S} & \citet{Simon2020ApJ...892..137S} & \citet{Pace2022} & \citet{Simon2020ApJ...892..137S} \\
Tucana V & \citet{Simon2020ApJ...892..137S} & \citet{Simon2020ApJ...892..137S} & \citet{Battaglia2022} & \citet{Hansen2024ApJ...968...21H} \\
Ursa Major I & \citet{Munoz2018ApJ...860...66M} & \citet{Garofalo2013ApJ...767...62G} & \citet{Pace2022} & \citet{Geha2026ApJ...999..140G} \\
Ursa Major II & \citet{Munoz2018ApJ...860...66M} & \citet{DallOra2012ApJ...752...42D} & \citet{Pace2022} & \citet{Geha2026ApJ...999..140G} \\
Ursa Minor & \citet{Munoz2018ApJ...860...66M} & \citet{Garofalo2025AAA...695A..88G} & \citet{Pace2022} & \citet{Geha2026ApJ...999..140G} \\
Virgo I & \citet{Homma2018PASJ...70S..18H} & \citet{Homma2024PASJ...76..733H} & -- & -- \\
Virgo II & \citet{Cerny2023ApJ...953....1C} & \citet{Cerny2023ApJ...953....1C} & -- & -- \\
Virgo III & \citet{Pai2026arXiv260725044P} & \citet{Pai2026arXiv260725044P} & \citet{Pai2026arXiv260725044P} & -- \\
Willman 1 & \citet{Munoz2018ApJ...860...66M} & \citet{Willman2006astro.ph..3486W} & \citet{Chiu2026ApJ..1002...55C} & \citet{Chiu2026ApJ..1002...55C} \\
\end{longtable}

\twocolumn
\section{Validation with mock galaxies}
\label{app:mocks}
To validate our method and the uncertainties of $V_R$ and $V_T$ (Table~\ref{tab:summary}), and to assess their significance, we repeated our analysis on mock samples of galaxies without rotation, expansion, or contraction.

For each galaxy in our study, we built $10^3$ mock samples. Each mock contains the same member stars as the real sample, with the same positions and PM uncertainties, but with synthetic PMs generated as follows:
\begin{enumerate}
    \item We assigned each star a random internal velocity in the plane of the sky, drawing its two components, $v_{R,i}$ and $v_{T,i}$, independently from a Gaussian distribution with zero mean and standard deviation $\sigma_v$, the line-of-sight velocity dispersion of the galaxy (from the LVDB). Since these velocities have zero mean, they reproduce the random motions of the stars without introducing any net rotation, expansion, or contraction.
    \item We converted these velocities into PMs by inverting the transformation used in our analysis. This transformation requires the systemic PM, distance, and systemic line-of-sight velocity of the galaxy, which we drew from Gaussian distributions centred on their measured values, with standard deviations equal to their uncertainties (for the systemic PM, a bivariate Gaussian including the correlation between its two components). In this way, the reference frame of each mock is not exactly the one assumed in the analysis, which reproduces the situation of the real galaxy, whose true systemic motion and distance are only known within their uncertainties. The resulting synthetic PMs include the systemic motion of the galaxy and the perspective effects due to the position of each star on the sky.
    \item Finally, we added the \textit{Gaia} measurement errors. For each star, we shifted $\mu_{\alpha*}$ and $\mu_\delta$ by random amounts drawn from a bivariate Gaussian distribution with zero mean, standard deviations equal to the PM uncertainties of that star in the \textit{Gaia} catalogue, and the same correlation between the two components. The synthetic PMs therefore have the same measurement errors, in size and direction, as the real ones.
\end{enumerate}

\begin{figure*}
    \centering
    \includegraphics[width=\linewidth]{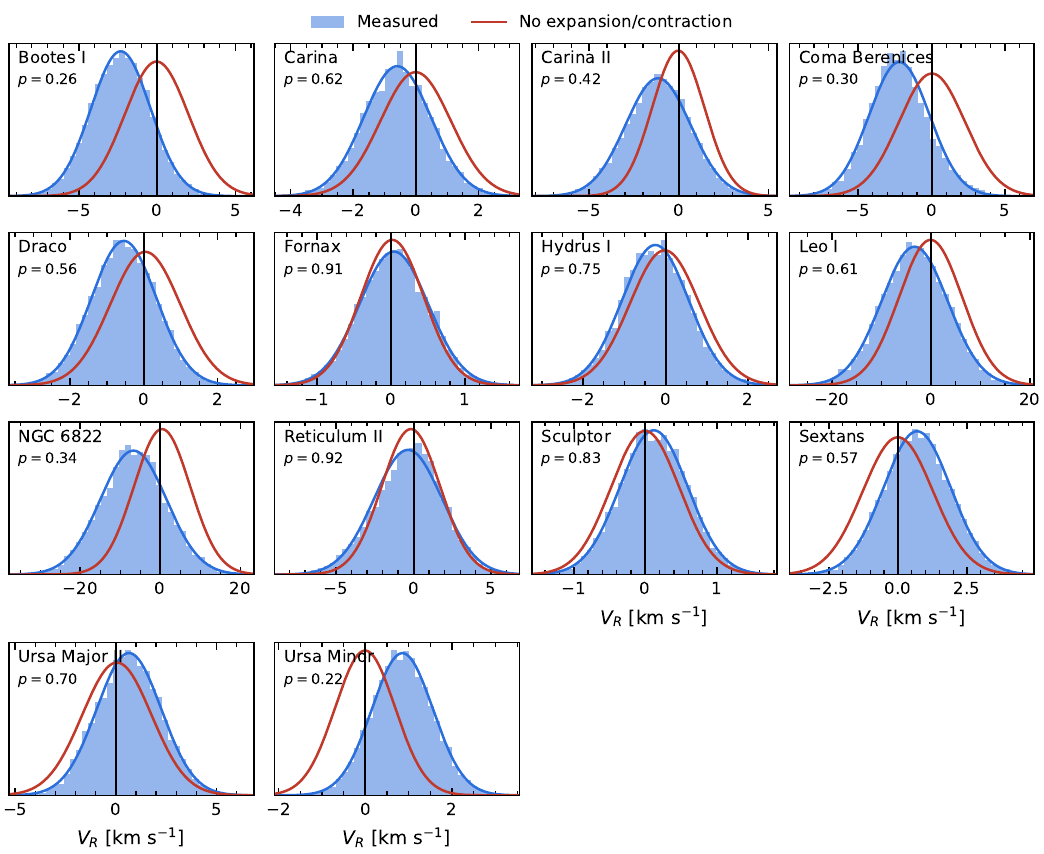}
    \caption{Distribution of $V_R$ of each galaxy compared with that of $10^3$ mock samples with no rotation, contraction or expansion. The blue histogram and curve show the distribution of the measured $V_R$ over the bootstrap iterations (Section~\ref{sec:kinematics}). The red curve shows the distribution of $V_R$ in the mock samples, and the black line marks $V_R = 0$. Each panel gives the fraction $p$ of mocks with $|V_R|$ at least as large as the measured one.}
    \label{fig:mocksVR}
\end{figure*}

\begin{figure*}
    \centering
    \includegraphics[width=\linewidth]{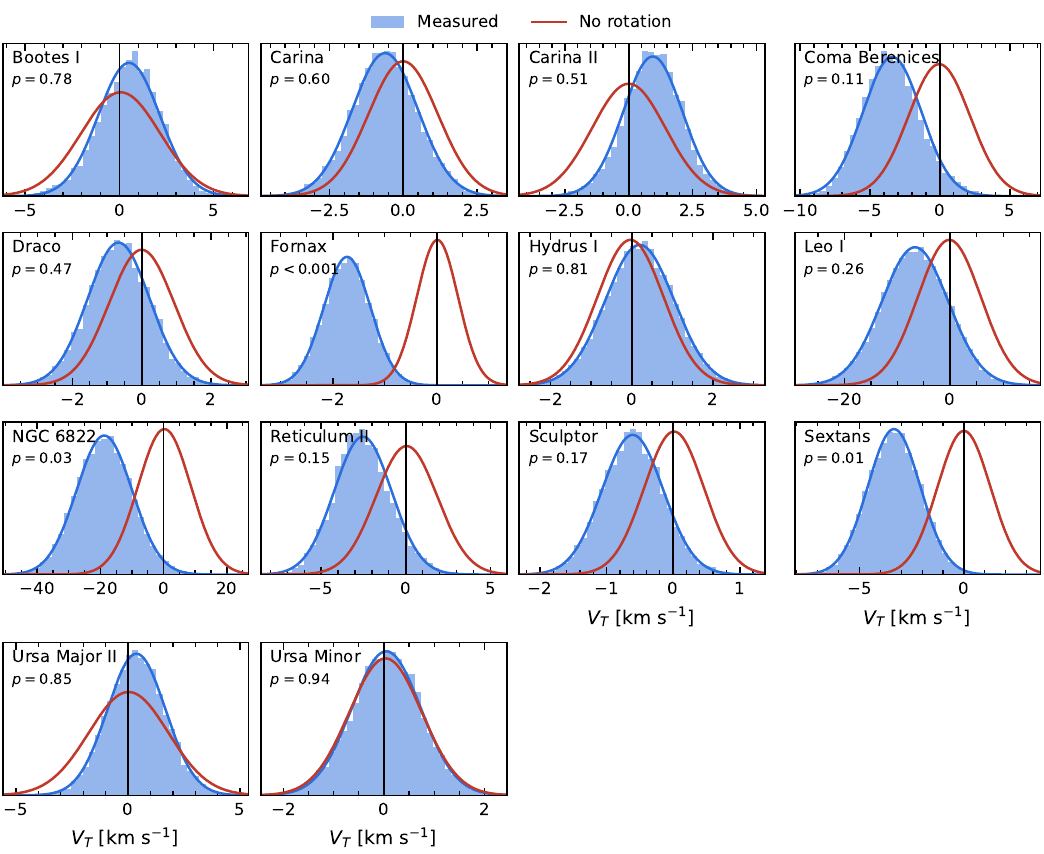}
    \caption{Same as Figure~\ref{fig:mocksVR}, but for $V_T$.}
    \label{fig:mocksVT}
\end{figure*}

Each mock was then analysed following the same procedure as for the actual galaxies (Section~\ref{sec:kinematics}). Figures~\ref{fig:mocksVR} and~\ref{fig:mocksVT} show, for each galaxy, the resulting distributions of $V_R$ and $V_T$ over the mocks (red curves), compared with those obtained in the actual galaxy over the bootstrap iterations (blue). All these distributions are close to Gaussian. Since the mock galaxies do not rotate, expand, or contract, their distributions should be centred on zero, and this is indeed the case for all galaxies. Our method therefore does not introduce spurious rotation, expansion, or contraction.

Table~\ref{tab:mocks} summarises the results obtained with the mocks for each galaxy and velocity component. The standard deviation of the velocities of the mocks, $\sigma_{\rm mock}$, gives the uncertainty expected from noise alone, so our uncertainties ($\delta V_R$ and $\delta V_T$) should be similar to it if they are correct. The ratio between our uncertainties (Table~\ref{tab:summary}) and $\sigma_{\rm mock}$ ranges from 0.72 to 1.22, with the largest deviations in the galaxies with the fewest members, as expected from statistical fluctuations, and is between 0.99 and 1.13 for the galaxies with the most significant values of $V_T$ (Fornax, NGC~6822, and Sextans). Our uncertainties are therefore realistic, and the significances $|V_j|/\delta V_j$ ($j = R, T$) given in Table~\ref{tab:summary} can be interpreted at face value.

The mocks also provide a direct measure of the significance of each measurement: the fraction $p$ of mock samples with a velocity at least as large, in absolute value, as the measured one. A small $p$ means that a galaxy without rotation, expansion, or contraction rarely produces the measured velocity. Values of $p$ measured for each galaxy and velocity component can also be found in Table~\ref{tab:mocks}. This can also be seen in Figures~\ref{fig:mocksVR} and~\ref{fig:mocksVT}. For $V_R$, the measured distributions overlap with those of the mocks in all galaxies ($p \geq 0.22$). For $V_T$, the measured distribution of Fornax lies entirely outside that of its mocks ($p < 0.001$), and those of Sextans and NGC~6822 lie in their tails ($p = 0.01$ and 0.03), whereas those of Coma Berenices, Reticulum~II, and Sculptor are only partially displaced from them ($p = 0.11$, 0.15, and 0.17, respectively), and those of the remaining galaxies overlap with them ($p \geq 0.2$).

Finally, the last two columns of Table~\ref{tab:mocks} give the 95th and 99th percentiles of $|V_T|/\sigma_v$ in the mocks, that is, the highest rotation-to-dispersion ratios expected in each galaxy from the random motions of the stars and the measurement uncertainties alone. Measured values of $|V_T|/\sigma_v$ below these limits can therefore be produced by noise alone. The 95th percentile is $\lesssim$0.35 for the classical dSphs except Leo~I. Only Fornax, Sextans, and NGC~6822 have measured values of $|V_T|/\sigma_v$ above their 95th percentiles, and only Fornax and Sextans above their 99th percentiles.

\begin{table*}
\caption{Analysis of the mock samples}
\label{tab:mocks}
\centering
\small
\setlength{\tabcolsep}{1.5pt}
\begin{tabular}{lcccccccc}
\toprule
 & \multicolumn{3}{c}{$V_R$} & \multicolumn{3}{c}{$V_T$} & & \\
\cmidrule(lr){2-4}\cmidrule(lr){5-7}
Galaxy & $\sigma_{\rm mock}$ & $\delta V/\sigma_{\rm mock}$ & $p$ & $\sigma_{\rm mock}$ & $\delta V/\sigma_{\rm mock}$ & $p$ & $(|V_T|/\sigma_v)_{95}$ & $(|V_T|/\sigma_v)_{99}$ \\
 & (km\,s$^{-1}$) & & & (km\,s$^{-1}$) & & & & \\
\midrule
Bo\"otes~I & 2.04 & 0.92 & 0.26 & 2.10 & 0.75 & 0.78 & 1.04 & 1.47 \\
Carina & 1.13 & 0.94 & 0.62 & 1.18 & 0.92 & 0.60 & 0.35 & 0.44 \\
Carina~II & 1.46 & 1.22 & 0.42 & 1.43 & 0.76 & 0.51 & 0.84 & 1.06 \\
C. Berenices & 2.25 & 0.87 & 0.30 & 2.20 & 0.93 & 0.11 & 1.29 & 1.70 \\
Draco & 0.95 & 0.93 & 0.56 & 0.94 & 0.94 & 0.47 & 0.20 & 0.25 \\
Fornax & 0.43 & 1.09 & 0.91 & 0.40 & 1.13 & $<$0.001 & 0.06 & 0.09 \\
Hydrus~I & 0.84 & 0.94 & 0.75 & 0.82 & 1.03 & 0.81 & 0.59 & 0.75 \\
Leo~I & 6.40 & 1.04 & 0.61 & 5.98 & 1.05 & 0.26 & 1.28 & 1.65 \\
NGC~6822 & 7.03 & 1.16 & 0.34 & 8.39 & 1.04 & 0.03 & 0.71 & 0.93 \\
Reticulum~II & 1.88 & 1.15 & 0.92 & 1.81 & 0.90 & 0.15 & 1.01 & 1.33 \\
Sculptor & 0.48 & 0.98 & 0.83 & 0.45 & 1.01 & 0.17 & 0.10 & 0.13 \\
Sextans & 1.27 & 0.96 & 0.57 & 1.27 & 0.99 & 0.01 & 0.31 & 0.39 \\
Ursa Major~II & 1.72 & 0.93 & 0.70 & 1.78 & 0.72 & 0.85 & 0.56 & 0.75 \\
Ursa Minor & 0.69 & 1.00 & 0.22 & 0.72 & 0.93 & 0.94 & 0.16 & 0.21 \\
\bottomrule
\end{tabular}
\tablefoot{$\sigma_{\rm mock}$: standard deviation of the velocities measured in the mock samples. $\delta V/\sigma_{\rm mock}$: ratio between the measured uncertainty (Table~\ref{tab:summary}) and $\sigma_{\rm mock}$. $p$: fraction of mocks with a velocity at least as large, in absolute value, as the measured one. $(|V_T|/\sigma_v)_{95}$ and $(|V_T|/\sigma_v)_{99}$: 95th and 99th percentiles of $|V_T|/\sigma_v$ in the mocks.}
\end{table*}

\section{Rotation in oblate models}
\label{app:oblate}
\subsection{Plane-of-sky rotation of oblate isotropic rotators}
The level of rotational support in elliptical and spheroidal galaxies
has traditionally been quantified by comparing observed line-of-sight
rotation velocities to the predictions for oblate isotropic rotator
models (i.e., oblate axisymmetric systems with isotropic random
motions and mean streaming confined to the azimuthal direction;
\citealp{Binney1978,binney05}). In this Appendix we generalize these
arguments to the case of the observed rotation velocities in the plane
of the sky.

For an oblate isotropic rotator, $\sigma \equiv \sigma_{\phi} =
\sigma_z = \sigma_R$ is the one-dimensional random velocity
dispersion, and $\overline{v_\phi^2} = \sigma^2 +
\overline{v_\phi}^2$, where $\overline{v_\phi}$ is the mean azimuthal
streaming. Here $\overline{\;\cdot\;}$ indicates an average over
velocities at a given position. The tensor virial theorem for such
models reduces to

\begin{equation}
   \langle \overline{v_\phi^2} \rangle /
   \langle \overline{v_z^2} \rangle = 2 \Omega(q_t) - 1 ,
\end{equation}

\noindent where $\langle \cdot \rangle$ indicates a density-weighted
average over space.\footnote{All global spatial averages are
  understood to be evaluated over a common range of ellipsoidal radii,
  so that the radial integrations cancel from the normalized averages,
  even if the total mass formally diverges when the model is extended
  to infinite radius.} Here $q_t$ is the intrinsic axial ratio, and

\begin{equation}
  \Omega(q_t) = {1 \over 2} {
 { \Bigl ( {1 \over {\sqrt{1 - e^2}}}
 {{\arcsin e} \over e} - 1 \Bigr ) } \over
 { \Bigl ( 1 - \sqrt{1 - e^2} {{\arcsin e} \over e}
 \Bigr ) } }   
\end{equation}

\noindent as given in Appendix A of \citet{vdmarel91}, with $e^2
\equiv 1 - q_t^2$.

We combine the global tensor virial theorem with a phenomenological
model for the internal structure. We assume that the mass density is
stratified on similar oblate spheroids, with $\rho\propto m^{-2}$ and
$m^2 \equiv R^2+(z^2/q_t^2)$, and that the corresponding kinematical
quantities are independent of radius, as consistent with the Jeans
equations. We approximate the variations with latitude that can be
inferred for families of detailed distribution functions for power-law
models \citep[e.g., ][]{evans94a,evans94b,debruijne96} with the simple
assumptions that $\sigma$ is spatially constant, while
$\overline{v_\phi} = V_e \cos \theta$ (compare Figure~8 of
\citealp{vitral26b}). Here $\theta$ is the latitude measured from the
equatorial plane and $V_e$ the mean azimuthal streaming in the
equatorial plane.  This yields that

\begin{equation}
\label{eq:TVT}  
  (V_e/\sigma)^2 = (2 / \alpha(q_t)) [ \Omega(q_t) - 1 ] ,
\end{equation}

\noindent where $\alpha(q_t) \equiv \langle \cos^2 \theta \rangle$,
which is given analytically as,

\begin{equation}
  \alpha(q_t)= [1 - (q_t^2 /e) \> {\rm arctanh} \> e] \> / \> e^2 .
\end{equation}

\noindent The tensor-virial relation is used here to normalize the
phenomenological velocity field, without requiring that the adopted
density and velocity moments exactly satisfy the local Jeans equations
of a fully self-consistent equilibrium model.

We now adopt a cylindrical coordinate system with the $z'$ axis
pointing towards the observer and $(R',\phi')$ in the plane
of the sky. The inclination $i$ defines the angle between the $z'$
axis and the $z$ symmetry axis of the oblate spheroid. The apparent
projected axial ratio $q_a$ is determined by

\begin{equation}
\label{eq:qa}
  q_a^2 = q_t^2 \sin^2 i + \cos^2 i
\end{equation}

\noindent By symmetry, $\langle \overline{v_{R'}} \rangle = \langle
\overline{v_{z'}} \rangle = 0$. The global mean projected azimuthal
velocity\footnote{i.e., the density-weighted average along the line of
  sight and over the plane of the sky, of the local velocity component
  along the azimuthal direction in the plane of the sky.} satisfies

\begin{equation}
\label{eq:skyrot}  
  \langle \overline{v_{\phi'}} \rangle \> / \> \sigma =
  \gamma(q_t,i) \> (V_e/\sigma)  .
\end{equation}

\noindent To evaluate the reduction factor $\gamma(q_t,i) \leq 1$, we
introduce spheroidal coordinates through $R=m\sqrt{1-u^2}$ and $z=q_t
\> m \> u$, where $-1\leq u\leq1$, and retain $\phi$ as the intrinsic
azimuthal coordinate.  Defining $s=\sin i$, $c=\cos i$, and
$D(u)=1-(1-q_t^2)u^2$, we obtain

\begin{eqnarray}
 \gamma&(&q_t,i)
 = \frac{1}{4\pi}
 \int_{-1}^{1}du
 \int_0^{2\pi}d\phi \nonumber\\
 && \times
 \frac{
 c(1-u^2)
 -s\,q_t\,u\sqrt{1-u^2}\sin\phi
 }{
 \sqrt{D(u)}
 \sqrt{
 (1-u^2)\cos^2\phi+
 [c\sqrt{1-u^2}\sin\phi-s\,q_t\,u]^2
 }
 }.
\end{eqnarray}

Upon combination of equations~(\ref{eq:TVT}) and~(\ref{eq:skyrot}),
the predicted global mean azimuthal velocity in the plane of the sky
satisfies

\begin{equation}
 \langle \overline{v_{\phi'}}\rangle \> / \> \sigma
 =
 \gamma(q_t,i)
 \left[
 \frac{2[\Omega(q_t)-1]}{\alpha(q_t)}
 \right]^{1/2}.
\end{equation}

\begin{figure*}
\centering  
\includegraphics[height=0.43\linewidth]{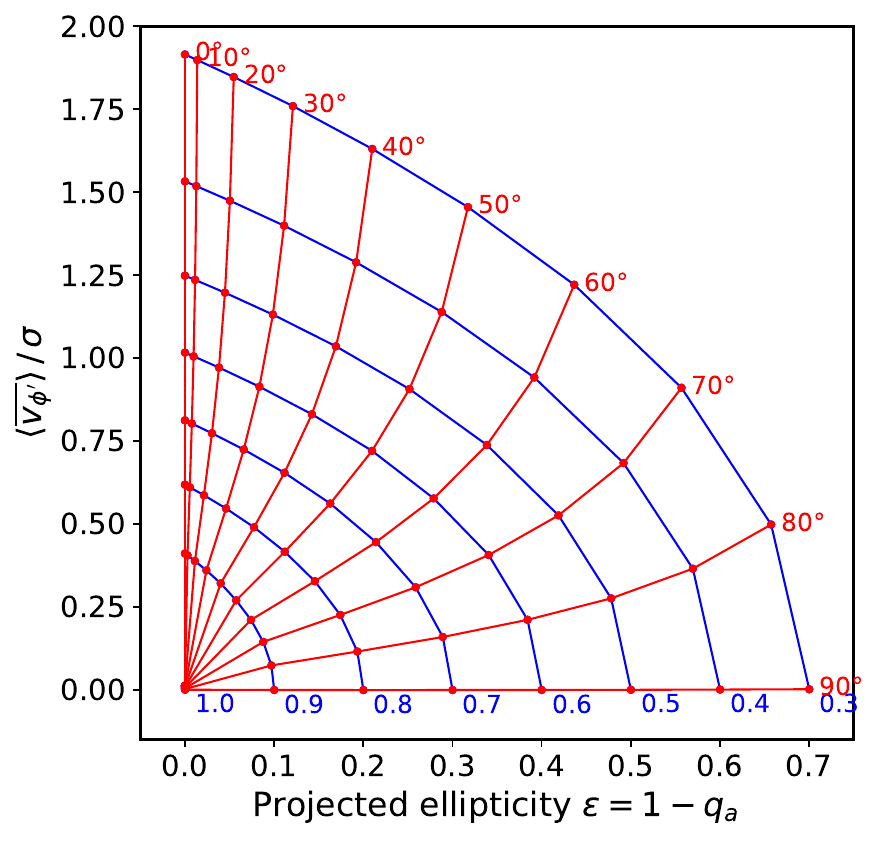}
\includegraphics[height=0.43\linewidth]{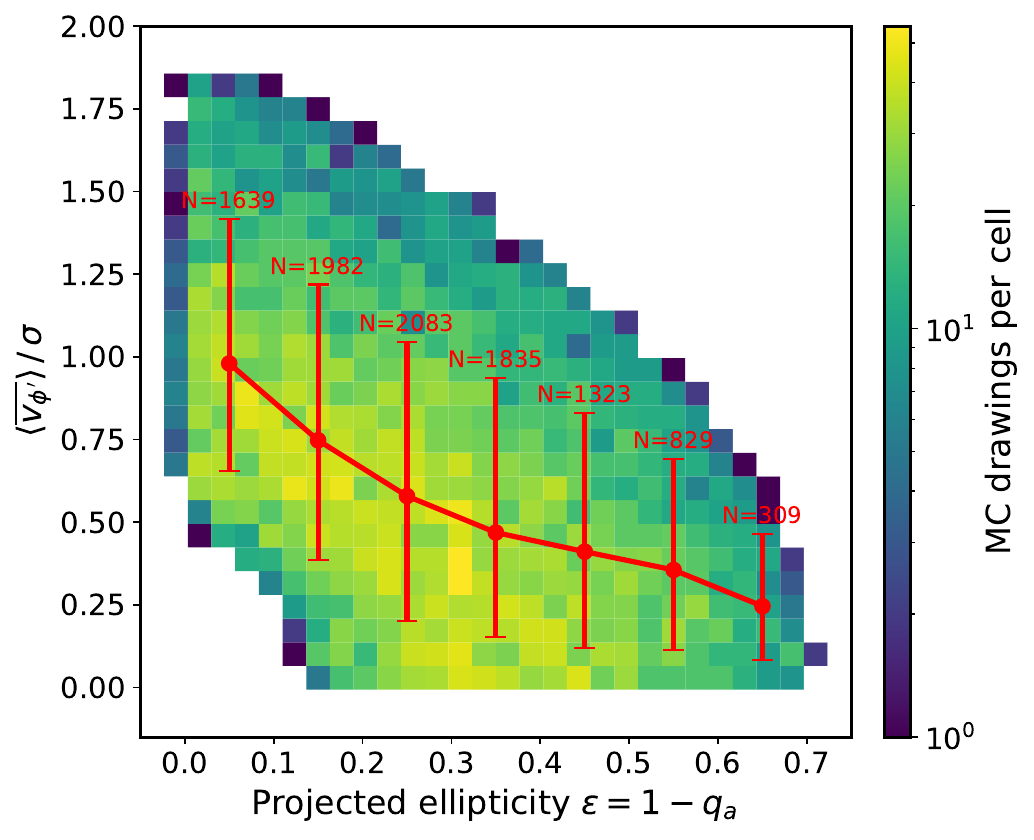}
\caption{Global mean azimuthal velocity in the plane of the sky
  $\langle \overline{v_{\phi'}}\rangle$, relative to the isotropic
  velocity dispersion $\sigma$, for oblate isotropic rotator models,
  plotted vs.~apparent ellipticity $\epsilon$. (a) a grid of models
  with different fixed intrinsic axial ratios $q_t$ (blue) and
  inclinations $i$ (red), as labeled. (b) relative density in this
  parameter space for a population of models with a realistic
  distribution of $q_t$, viewed at random orientations. Red points
  with error bars, connected by a solid line, show the medians over
  0.1-size bins in ellipticity, with their surrounding 68\% confidence
  intervals.}
\label{fig:TVT}
\end{figure*}

\noindent Figure~\ref{fig:TVT}a shows this ratio as a function of the
apparent ellipticity $\epsilon \equiv 1-q_a$, for a grid of intrinsic
axial ratios $q_t$ and inclinations $i$. The predictions span a wide
range of values between zero and some maximum, at any given
ellipticity.  Hence, a low observed value of $\langle
\overline{v_{\phi'}}\rangle \> / \> \sigma$ for any given galaxy does
not necessarily imply that it must have anisotropic velocity
dispersions.

When galaxy rotation is observed in both the line-of-sight direction
and in the plane of the sky (the former scaling as $\sin i$ and the
latter as $\cos i$), it is in principle possible to determine the
inclination \citep{vdven06,bianchini18}. However, in general the
values of $(q_t,i)$ are not generally known for any given galaxy, only
the ellipticity defined by their combination. Nonetheless, since
galaxies are observed at random inclinations, the distribution of
intrinsic axial ratios $q_t$ of a population of galaxies can be
obtained from their distribution of observed ellipticities
\citep{lambas92}. The distribution of $\langle
\overline{v_{\phi'}}\rangle \> / \> \sigma$ can therefore be
calculated as well. To obtain it, we draw $10^4$ combinations in
MC fashion of the inclination $i$ (for random 3D viewing) and
$q_t$ (from equation~(2) of \citealp{Vitral2024}\footnote{This pertains
  to giant elliptical galaxies, since a similar characterization for
  dwarf spheroidals is not readily available.}, with a cut-off below
$q_t = 0.3$). The resulting density of points is shown in
 Figure~\ref{fig:TVT}b.

Models with higher observed ellipticity tend to be intrinsically
flatter, and hence have more intrinsic rotation. However, such
galaxies also tend to be observed at higher inclinations, so that less
of the rotation is observed in the plane of the sky. These competing
effects conspire to make $\langle \overline{v_{\phi'}}\rangle \> / \>
\sigma$ non-zero at all ellipticities. The median for the simulated
population increases from $\sim 0.25$ at $\epsilon = 0.7$ to $\sim
1.0$ at $\epsilon = 0.0$. But there is significant scatter at all
ellipticities, with typical 68\% confidence intervals for $\epsilon
\lesssim 0.5$ of $-0.35$ to $+0.45$ from the median. The majority of
the observed rotation velocities for our sample of dwarfs (see
Figure~\ref{fig:vt_sigma_ellipticity}) fall below those expected for a population of oblate
isotropic rotator models. This implies that they are generally
flattened by anisotropic velocity dispersions, and not by
rotation. But for any individual galaxy, more detailed modeling of the
combined line-of-sight and plane-of-sky rotation velocities would be
required to establish this.

\subsection{Line-of-sight rotation}
To estimate the rotation along the line of sight with the same models, we define
$V_{\rm maj}$ as the density-weighted mean line-of-sight velocity on the projected
major axis. By analogy with equation~(\ref{eq:skyrot}), it can be written as
\begin{equation}
  V_{\rm maj} / \sigma = \zeta(q_t,i) \> (V_e/\sigma) .
  \label{eq:zeta_def}
\end{equation}
At a distance $x'$ from the centre along the projected major axis, and at a depth $z'$
along the line of sight, the adopted $\overline{v_\phi} = V_e \cos\theta$ projects to a
line-of-sight velocity $V_e \sin i \> x' / (x'^2 + z'^2)^{1/2}$, while the density is
$\rho \propto [x'^2 + (q_a/q_t)^2 z'^2]^{-1}$. The density-weighted average over $z'$ is
independent of $x'$, and can be expressed in terms of elementary functions as
\begin{equation}
  \zeta(q_t,i) = \frac{2}{\pi} \> \sin i \> \frac{\arccos p}{\sqrt{1-p^2}} ,
  \qquad p \equiv q_t/q_a .
  \label{eq:zeta}
\end{equation}
The factor that multiplies $\sin i$ accounts for the depth of the galaxy along the line of sight. It increases from $2/\pi$ for $p=1$ (an edge-on or spherical system) to unity for an infinitely thin disc. For density profiles steeper than $m^{-2}$ it would be closer to unity. For example, for $p=1$ it would be $\pi/4 \approx 0.79$ for the $m^{-3}$ profile adopted by \citet{Binney1978}, and 0.88 for $m^{-5}$, instead of $2/\pi \approx 0.64$. This would lower the $V_e/\sigma$ inferred from a given $V_{\rm maj}$.

Combining equations~(\ref{eq:skyrot}) and~(\ref{eq:zeta_def}) yields
\begin{equation}
  \langle \overline{v_{\phi'}} \rangle / V_{\rm maj} = \gamma(q_t,i) / \zeta(q_t,i) ,
  \label{eq:gammazeta}
\end{equation}
which depends mainly on the inclination: for $0.3 \leq q_t \leq 0.95$ it is in the range
2.10--2.17 for $i=30^\circ$, 1.25--1.36 for $i=45^\circ$, and 0.73--0.91 for
$i=60^\circ$. Equation~(\ref{eq:qa}) requires that $\cos i \leq q_a$, so a galaxy with a
given apparent ellipticity cannot be seen arbitrarily close to face-on. The ratio in
equation~(\ref{eq:gammazeta}) therefore has a maximum value for each $\epsilon$, e.g.
1.34 for $\epsilon = 0.27$, 1.28 for $\epsilon = 0.29$, and 0.79 for $\epsilon = 0.55$.
No oblate model of the family considered here can exceed it.

\subsection{Derivation of the intrinsic rotation and inclination}
For a galaxy with measured $q_a$, $\langle \overline{v_{\phi'}} \rangle/\sigma$, and
$V_{\rm maj}/\sigma$, equations~(\ref{eq:qa}), (\ref{eq:skyrot}), and~(\ref{eq:zeta_def})
are three relations for the three unknowns $(q_t, i, V_e/\sigma)$. However, because of the
measurement uncertainties, the observed ratio can exceed the maximum above, in which case
there is no exact solution. We therefore derived the posterior distribution of the three
parameters by importance sampling, as follows. Here, $V_e/\sigma$ is a free parameter,
that is, we do not impose the value required for an oblate isotropic rotator
(equation~\ref{eq:TVT}). The comparison between both values then shows whether rotation
alone can explain the flattening of each galaxy.

The observed quantities are $q_a = 1-\epsilon$, $V_T$, and
$V_{\rm LOS}(R_{\rm h}) = (k_{\rm E} \sin {\rm PA} + k_{\rm N} \cos {\rm PA}) \, R_{\rm h}$.
Here, $V_T$ is the global rotation in the plane of the sky derived in this work, and
$k_{\rm E}$ and $k_{\rm N}$ are the components of the line-of-sight velocity gradient
towards the east and north from \citet{delPino2026b}. The ellipticity, $\epsilon$, the
position angle of the photometric major axis, PA, the semi-major half-light radius,
$R_{\rm h}$, and the line-of-sight velocity dispersion, $\sigma_v$, are taken from the
LVDB, together with their uncertainties. For each galaxy, we drew $10^5$ models as
follows. We first drew $q_a$ from a normal distribution with the measured value and
uncertainty, which accounts for the observed ellipticity, and then an inclination for a
random orientation, with $\cos i$ uniform between 0 and $q_a$, the range allowed by
equation~(\ref{eq:qa}). The intrinsic axial ratio, $q_t$, then follows from
equation~(\ref{eq:qa}), and we only kept the models with $q_t \geq 0.2$. Finally, we drew
$V_e/\sigma$ from a uniform distribution between 0 and 2. We predicted $V_T$ and
$V_{\rm LOS}(R_{\rm h})$ for each model with equations~(\ref{eq:skyrot})
and~(\ref{eq:zeta_def}), and weighted it by
\begin{equation}
  w \propto \frac{q_a^2}{q_t \sin^2 i} \,
  \exp \left[ -\frac{(V_T^{\rm obs} - V_T^{\rm mod})^2}{2\,\delta_{V_T}^2}
  -\frac{(V_{\rm LOS}^{\rm obs} - V_{\rm LOS}^{\rm mod})^2}{2\,\delta_{V_{\rm LOS}}^2} \right] ,
  \label{eq:weights}
\end{equation}
where $\delta_{V_T}$ and $\delta_{V_{\rm LOS}}$ are the measurement uncertainties. The first
factor corrects for drawing $q_a$ and $i$ instead of $q_t$, so that the prior on $q_t$ is
uniform. Since the observed $q_a$ was already used to draw the models, it does not enter
the weights again. Since the sense of rotation is unknown, we allowed both signs for each
predicted velocity. The uncertainties in $\sigma_v$, $R_{\rm h}$, and PA were propagated by
drawing their values for each model from normal distributions.

The values of $q_t$, $i$, and $V_e/\sigma$ in Table~\ref{tab:incl} are the weighted medians
and the 16th and 84th percentiles. For each model, we also computed $f_{\rm iso}$, the ratio
between its $V_e/\sigma$ and that of an oblate isotropic rotator of the same $q_t$
(Eq.~\ref{eq:TVT}), and adopted its 97.5th percentile as an upper limit.

The details of the predictions presented here generally depend on the
adopted model for the internal structure, including radial variations
of the kinematics, the possible presence of a dark halo, and whether
the luminous and dark matter distributions have similar
flattening. However, the generic qualitative results, as well as the
implications for our observed sample, should be robust.

\section{Orbits}
\label{app:orbits}
We derived the orbits of the dwarfs of our sample following the procedure described in \citet{MartinezGarcia2026}. As initial conditions, we used the sky positions, distances, and line-of-sight velocities listed in the LVDB, and the QSO-corrected systemic PMs derived with \textit{Gaia} DR4 by \citet{delPino2026b}. The orbits were integrated backwards in time over the last 5\,Gyr in the time-evolving L2M10 potential of \citet{Vasiliev2024}, which models the interacting MW--LMC system.

For each galaxy we propagated the uncertainties with a MC scheme of $10^3$ realisations. In each of them, the positions and line-of-sight velocity were drawn from normal distributions, and the systemic PMs from a bivariate random normal distribution, using the uncertainties and correlation coefficients of \citet{delPino2026b}. The sampled positions and velocities were transformed to Galactocentric Cartesian coordinates with \texttt{Astropy} \citep{Astropy2013, Astropy2018}, adopting $R_{0} = 8.277 \pm 0.009$\,kpc \citep{GRAVITY2022}, $z_{\odot} = 20.8 \pm 0.3$\,pc \citep{BennettBovy2019}, and $(V_{R,\odot}, V_{\phi,\odot}, V_{z,\odot}) = (-12.9 \pm 3.0,\ 245.6 \pm 1.4,\ 7.78 \pm 0.09)$\,km\,s$^{-1}$ \citep{DrimmelPoggio2018}. The  orbit was then integrated with the \texttt{orbit} method of \texttt{AGAMA} \citep{AGAMA2018, AGAMA2019}.

\begin{figure*}[h]
    \centering
    \includegraphics[width=\linewidth]{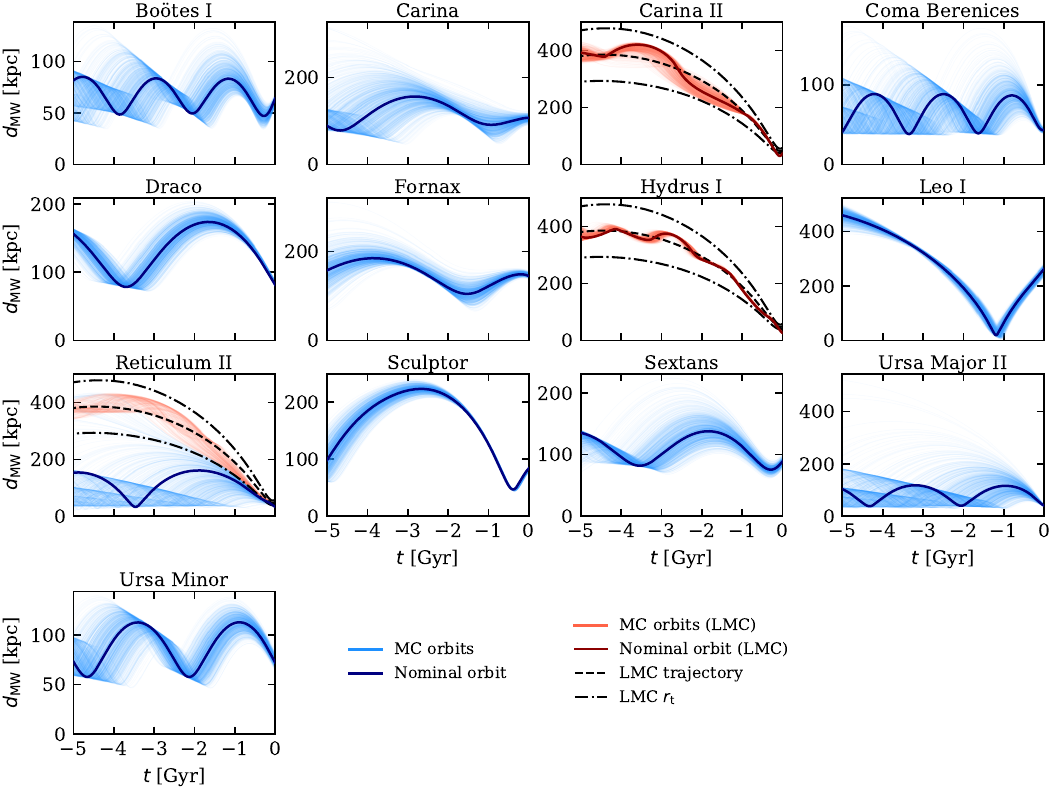}
    \caption{Orbits of the galaxies of our sample in the L2M10 potential. The panels show the Galactocentric distance as a function of time for each dwarf. Thin blue lines show the MC realisations and the thick line the nominal orbit, integrated without uncertainties. For the potential LMC satellites, red lines mark the realisations associated with the LMC, and the black dashed and dash-dotted lines show the LMC trajectory and its tidal radius, respectively.}
    \label{fig:orbits}
\end{figure*}

The orbits are shown in Figure~\ref{fig:orbits}, and Table~\ref{tab:orbits_MW} lists the distance and time of the most recent pericentre and apocentre of each galaxy with respect to the MW. The values are the medians over the realisations, and the uncertainties are given by their 16th and 84th percentiles. For the potential LMC satellites, we also computed the orbital parameters with respect  to the LMC. Following \citet{MartinezGarcia2026}, we consider a realisation to be associated with the LMC if the dwarf completes at least one orbit around the LMC within its tidal radius, that is, if it has at least two pericentres around the LMC and either two of them or one apocentre lie within this radius. The fraction of associated realisations, together with the pericentres and apocentres with respect to the LMC, are given in Table~\ref{tab:orbits_LMC}.

\begin{table}
\centering
\caption{Orbital parameters with respect to the MW for the dwarfs studied in this work}
\label{tab:orbits_MW}
\renewcommand{\arraystretch}{1.4}
\setlength{\tabcolsep}{2.6pt}
\footnotesize
\begin{tabular}{lcccccc}
\toprule
Galaxy & $r_{\rm peri}$ & $t_{\rm peri}$ & $f_{\rm peri}$ & $r_{\rm apo}$ & $t_{\rm apo}$ & $f_{\rm apo}$ \\
 & (kpc) & (Gyr) & & (kpc) & (Gyr) & \\
 (1) & (2) & (3) & (4) & (5) & (6) & (7)\\
\midrule
\midrule
Bo\"{o}tes~I & $47^{+5}_{-5}$ & $-0.28^{+0.03}_{-0.02}$ & 1.000 & $83^{+13}_{-9}$ & $-1.16^{+0.09}_{-0.11}$ & 1.000 \\
Carina & $92^{+16}_{-19}$ & $-0.89^{+0.19}_{-0.05}$ & 0.982 & $108^{+5}_{-6}$ & $-0.02^{+0.01}_{-0.02}$ & 0.996 \\
Carina II & $29.7^{+0.5}_{-0.5}$ & $-0.07^{+0.00}_{-0.00}$ & 1.000 & $413^{+9}_{-12}$ & $-3.64^{+0.07}_{-0.10}$ & 0.966 \\
C. Berenices & $43^{+2}_{-1}$ & $-0.03^{+0.00}_{-0.01}$ & 1.000 & $86^{+18}_{-13}$ & $-0.8^{+0.1}_{-0.2}$ & 1.000 \\
Draco & $78^{+2}_{-3}$ & $-3.7^{+0.2}_{-0.2}$ & 1.000 & $174^{+8}_{-8}$ & $-1.6^{+0.1}_{-0.1}$ & 1.000 \\
Fornax & $104^{+16}_{-15}$ & $-1.52^{+0.04}_{-0.03}$ & 1.000 & $149^{+3}_{-3}$ & $-0.20^{+0.02}_{-0.03}$ & 1.000 \\
Hydrus I & $353^{+6}_{-7}$ & $-3.35^{+0.06}_{-0.08}$ & 1.000 & $375^{+4}_{-5}$ & $-2.90^{+0.08}_{-0.08}$ & 1.000 \\
Leo I & $19^{+8}_{-6}$ & $-1.19^{+0.06}_{-0.07}$ & 1.000 & $389.8^{+4.2}_{-0.2}$ & $-4.95^{+0.02}_{-0.03}$ & 0.003 \\
Reticulum II & $36^{+326}_{-3}$ & $-2.8^{+1.0}_{-1.4}$ & 0.789 & $161^{+253}_{-69}$ & $-1.9^{+0.8}_{-1.7}$ & 0.983 \\
Sculptor & $47.0^{+0.9}_{-0.9}$ & $-0.39^{+0.01}_{-0.01}$ & 1.000 & $223^{+5}_{-6}$ & $-2.67^{+0.08}_{-0.08}$ & 1.000 \\
Sextans & $76^{+5}_{-4}$ & $-0.29^{+0.02}_{-0.02}$ & 1.000 & $139^{+19}_{-15}$ & $-1.8^{+0.1}_{-0.2}$ & 1.000 \\
Ursa Major II & $40^{+3}_{-3}$ & $-2.0^{+0.5}_{-0.9}$ & 0.980 & $115^{+47}_{-28}$ & $-0.9^{+0.3}_{-0.5}$ & 0.998 \\
Ursa Minor & $58^{+4}_{-4}$ & $-2.1^{+0.2}_{-0.2}$ & 1.000 & $113^{+8}_{-8}$ & $-0.89^{+0.09}_{-0.09}$ & 1.000 \\
\bottomrule
\end{tabular}
\tablefoot{Columns: ($1$) galaxy; ($2$--$3$) Galactocentric distance and time of the most recent pericentre; ($4$) fraction of realisations in which it is found; ($5$--$6$) Galactocentric distance and time of the most recent apocentre; ($7$) fraction of realisations in which it is found. NGC~6822 is not included, since the reconstruction of its orbit would require considering the potential of M31 (Section~\ref{ref:interactionmw}).}
\end{table}

\begin{table}
\centering
\caption{Orbital parameters with respect to the LMC for the potential LMC satellites studied in this work}
\label{tab:orbits_LMC}
\renewcommand{\arraystretch}{1.4}
\setlength{\tabcolsep}{2.75pt}
\begin{tabular}{lccccc}
\toprule
Galaxy & $r_{\rm peri}^{\rm LMC}$ & $t_{\rm peri}^{\rm LMC}$ & $r_{\rm apo}^{\rm LMC}$ & $t_{\rm apo}^{\rm LMC}$ & $f_{\rm LMC}$ \\
 & (kpc) & (Gyr) & (kpc) & (Gyr) & \\
 (1) & (2) & (3) & (4) & (5) & (6) \\
\midrule
\midrule
Carina II & $3.5^{+1.0}_{-0.5}$ & $-0.85^{+0.01}_{-0.01}$ & $47.8^{+0.7}_{-0.7}$ & $-0.32^{+0.00}_{-0.00}$ & 1.000 \\
Hydrus I & $9^{+1}_{-1}$ & $-0.26^{+0.01}_{-0.01}$ & $33.8^{+0.3}_{-0.3}$ & $-0.76^{+0.03}_{-0.04}$ & 1.000 \\
Ret. II & $15.9^{+0.5}_{-0.6}$ & $-0.17^{+0.01}_{-0.01}$ & $57^{+12}_{-10}$ & $-1.0^{+0.2}_{-0.3}$ & 0.318 \\
\bottomrule
\end{tabular}
\tablefoot{Columns: ($1$) galaxy; ($2$--$3$) distance to the LMC and time of the most recent pericentre around it; ($4$--$5$) distance to the LMC and time of the most recent apocentre around it, both computed over the realisations associated with the LMC; ($6$) fraction of realisations associated with the LMC.}
\end{table}

\end{appendix}
\end{document}